\documentclass[preprint,11pt]{elsarticle}

\usepackage[a4paper, margin=1in]{geometry} 

\usepackage[T1]{fontenc}
\usepackage[utf8]{inputenc}
\usepackage{lmodern} 
\usepackage{microtype} 
\usepackage{amsmath, amssymb, amsfonts, bm}
\numberwithin{equation}{section} 
\usepackage{upgreek}

\usepackage{graphicx}
\usepackage[justification=centering,singlelinecheck=false]{caption}
\usepackage{subcaption}
\usepackage{float}
\usepackage[colorlinks=true, linkcolor=blue, citecolor=blue, urlcolor=blue]{hyperref}

\usepackage{indentfirst} 
\usepackage{siunitx} 
\usepackage{physics} 
\usepackage{nomencl} 
\usepackage{booktabs} 
\usepackage{xcolor} 
\usepackage{multirow}
\usepackage{comment}

\begin{document}

\begin{frontmatter}

\title{A multispecies lattice Boltzmann framework towards plasma-like systems}
\author[1]{Shiladitya Patnaik\corref{cor1}}
\ead{shiladityapatnaik.patnaik@postgrad.manchester.ac.uk}
\author[1]{Alex Skillen}
\author[1]{Alessandro De Rosis}
\affiliation[1]{
    organization={Department of Mechanical and Aerospace Engineering, The University of Manchester},
    city={Manchester},
    postcode={M13 9PL},
    country={United Kingdom}
}

\cortext[cor1]{Corresponding author}

\begin{abstract}

In this paper, a multispecies fluid framework is presented for plasma-like system based on drag coupling. The present formulation incorporates a collision-frequency-parameterised forcing term proportional to the relative velocity between species, providing direct control over the rate of interspecies momentum relaxation. The model conserves species mass and total momentum by construction, as demonstrated. Analytical characterisation of the discrete-time relaxation dynamics reveals distinct monotonic and oscillatory regimes, with quantitative agreement between theory and simulation confirmed under both spatially uniform and varying initial conditions, as well as under externally imposed forcing. The framework is extended to self-consistent electromagnetic coupling through a quasi-static approximation, in which the electromagnetic fields are assumed to respond instantaneously to the fluid evolution which is valid when fluid timescales are much larger than electromagnetic propagation timescales. Under this reduction, Maxwell's equations yield Poisson equations for the electric potential and the out-of-plane magnetic field, sourced directly by the charge and current densities computed from the species variables without auxiliary evolution equations. Validation benchmarks for both electric and magnetic coupling are derived analytically from the governing equations of the coupled system, providing reproducible reference solutions. The influence of electrostatic screening length on numerical stability is examined, identifying a resolution-dependent constraint that must be accounted for when selecting simulation parameters. The framework is implemented using a two-species central-moments-based lattice Boltzmann method, though the proposed formulation is solver-agnostic and extensible to multiple species, alternative collision operators, and other Navier-Stokes fluid solvers.

\end{abstract}


\end{frontmatter}

\section{Introduction}

Charged multispecies systems, including plasmas, electrolytes, and ionised gases, are governed by the coupled evolution of species transport and self-consistent electromagnetic fields \cite{ElectrolyteTBK}. The motion of individual species generates charge and current densities, which in turn produce electromagnetic fields that act back on the species through the Lorentz force. The accurate numerical simulation of such systems therefore requires a framework capable of capturing this bidirectional coupling while resolving interspecies momentum exchange at the continuum level.

A range of computational approaches has been developed to model these systems. Magnetohydrodynamic (MHD) formulations treat the mixture as a single conducting fluid, capturing large-scale electromagnetic behaviour but neglecting species-level dynamics and interspecies transport \cite{MHD_TBK, PlasmaPhysicsTBK}. Electrohydrodynamic models retain limited species information but require the introduction of an additional evolution equation for the charge density \cite{EHD_1, EHD_2, EHD_3}. Similarly, extended MHD formulations often involve separate evolution equations for current density \cite{MHD_1, MHD_2, MHD_3}. More detailed species-resolved fluid models, including two-fluid and multi-fluid approaches, evolve each species independently and incorporate increasingly rich transport physics, such as viscous stresses, heat fluxes, and interspecies friction \cite{2Fluid_1, 2Fluid_2, 2Fluid_3, Fluid_plasma}. However, these formulations typically rely on additional field equations to close the electromagnetic coupling and do not provide a simple, independent parameterisation of interspecies momentum exchange.

In parallel, kinetic approaches based on Boltzmann or Vlasov descriptions, as well as particle-in-cell methods, provide high-fidelity representations of electromagnetic interactions and non-equilibrium effects \cite{Boltzmann_TBK, PIC_birdsall, PIC_tutorial}. These methods naturally capture velocity-space dynamics and wave-particle interactions, but their computational cost remains substantial due to the high dimensionality of phase space or the need to resolve large particle ensembles. Indeed, for problems in which the primary interest lies in macroscopic transport and coupling behaviour, fluid-based approaches offer a more tractable alternative.

Indeed, the lattice Boltzmann method (LBM) provides a flexible framework for such fluid-level modelling \cite{LBM_Principles, LBM_TBK}. Derived from kinetic theory, LBM evolves discretised distribution functions (also known as collections or populations) on a lattice and naturally accommodates multiple species through separate sets for each. This structure enables straightforward extension to multispecies and multiphysics systems while avoiding the pressure-velocity coupling present in conventional Navier-Stokes solvers. Interestingly, multispecies LBM formulations have been applied successfully to plasma-like systems involving ions and electrons \cite{Plasma_LBM_1, Plasma_LBM_2, Plasma_LBM_3, Plasma_LBM_4}. In conventional electron-ion plasmas, the large mass disparity between species introduces additional numerical challenges, since electron and ion dynamics evolve on widely separated temporal and spatial scales. Several existing plasma-LBM formulations address this by employing specialised treatments to represent both species on a common lattice \cite{Plasma_LBM_1, Plasma_LBM_2, Plasma_LBM_3, Plasma_LBM_4}. The present work instead considers positively and negatively charged species of comparable mass, making it more directly applicable to pair-ion plasma systems \cite{pair_ion_plasma_1, pair_ion_plasma_2}. This simplification removes the extreme scale separation associated with electron-ion plasmas and allows the electromagnetic coupling and interspecies momentum exchange mechanisms to be examined in isolation. In these approaches, interspecies coupling is typically introduced through the equilibrium distribution using the barycentric (density-weighted) velocity of the mixture. This formulation based on such barycentric velocity equilibrium (BVE) ensures conservation of total momentum but induces an implicit relaxation of species velocities toward the mixture velocity, without providing an independent parameter controlling the associated timescale.

Another challenge arises in the treatment of electromagnetic fields. Previous LBM-based studies have coupled multispecies formulations to full Maxwell solvers, commonly using finite-difference time-domain methods \cite{Plasma_LBM_3, Plasma_LBM_4}. However, the characteristic timescales of electromagnetic wave propagation and fluid evolution differ by several orders of magnitude. Resolving both simultaneously requires either subcycling the electromagnetic solver or adopting restrictive timestep constraints, leading to significant computational overhead and often limiting simulations to regimes dominated by electromagnetic dynamics.

The present work addresses the aforementioned limitations by introducing a species-resolved fluid framework with an explicit and controllable interspecies momentum exchange mechanism and a self-consistent electromagnetic coupling that avoids auxiliary evolution equations. In the present model, interspecies coupling is represented through a drag-based forcing term acting on the relative velocity between species, parameterised by a collision frequency. Such interspecies friction terms arise naturally in collisional plasma transport theory~\cite{Braginskii1965} and have also been employed in two-fluid plasma formulations~\cite{Biermann_2fluid_drag}. Within the present framework, the term provides direct control over the momentum relaxation rate and recovers the standard BVE formulation as a limiting case. To treat the electromagnetic fields, a quasi-static approximation is adopted, appropriate for regimes in which electromagnetic propagation occurs on timescales much shorter than the fluid evolution. Under this approximation, displacement current is neglected and Maxwell’s equations reduce to Poisson problems for the electric potential and the out-of-plane magnetic field. The charge and current densities entering these equations are computed directly from the species mass densities and velocities, eliminating the need for auxiliary evolution equations. The resulting fields are then coupled back to the species through the Lorentz force, yielding a fully self-consistent coupling at the fluid level.

The proposed framework is implemented within a multiple-relaxation-time non-orthogonal central-moments lattice Boltzmann formulation in two dimensions~\cite{Non_CM_1}. This choice over standard LBMs based on the canonical single-relaxation-time collision operator is justified by the superior properties in terms of stability~\cite{geier2006cascaded}. Three main contributions are given. First, an explicit macroscopic implementation of drag-based interspecies coupling is developed within the CM-LBM framework, providing independent control of momentum exchange and extending naturally to multiple species. Second, a quasi-static electromagnetic coupling architecture is introduced, enabling self-consistent field-fluid interaction without the computational overhead associated with full Maxwell solvers. Third, a set of analytical validation benchmarks is derived by linearising the coupled system and reducing it, via Fourier analysis, to a damped harmonic oscillator governing charge density perturbations. This reduction is performed separately for electric and magnetic coupling pathways, yielding closed-form predictions for the oscillation frequency and providing a set of tractable verification problems for the coupled framework. The interspecies coupling is analysed and verified under uniform relaxation, spatially varying initial conditions, and externally imposed forcing. The electromagnetic extension is validated against the derived analytical benchmarks, and the influence of electrostatic screening length on numerical stability is examined. 

The remainder of this paper is organised as follows. \autoref{sec:methodology} presents the methodology, including the central-moments-based lattice Boltzmann formulation, the drag-based interspecies coupling, and the quasi-static Poisson-based electromagnetic coupling. \autoref{sec:2LB_model} presents the hydrodynamic validation of the two-species model, and \autoref{sec:2LB_2Poisson_model} extends the framework to the electromagnetically coupled system. Conclusions are given in \autoref{sec:conclusion}. The derivation of the quasi-static magnetic field Poisson equation is provided in \ref{sec:magnetic_poisson_derivation}, and the analytical benchmarks for the quasi-static electric and magnetic coupling are derived in \ref{sec:phi_LB_derivation} and \ref{sec:bz_LB_derivation}, respectively.

\section{Methodology}   \label{sec:methodology}
This section presents the governing equations and the corresponding lattice Boltzmann formulation used to discretise the multispecies system.

\subsection{Governing equations}

We consider a two-dimensional Cartesian domain with coordinates $(x,y)$ and a multispecies fluid composed of two interacting species, indexed by $s \in \{p,m\}$. For each species, the governing equations consist of mass and momentum conservation. The former reads as
\begin{equation}
    \partial_t \rho_s + \boldsymbol{\nabla} \cdot (\rho_s \mathbf{u}_s) = 0,
\end{equation}
where $\partial_t$ is the partial derivative with respect to the time $t$, $\rho_s$ and $\mathbf{u}_s = [u_{s,x},\,u_{s,y}]$ denote the mass density and velocity of species $s$, respectively, and $\boldsymbol{\nabla} = [\partial_x,\,\partial_y]$ is the gradient operator. The latter is given by
\begin{equation}
    \partial_t (\rho_s \mathbf{u}_s) + \boldsymbol{\nabla} \cdot (\rho_s \mathbf{u}_s \mathbf{u}_s)
    = -\boldsymbol{\nabla} p_s + \boldsymbol{\nabla} \cdot \boldsymbol{\tau}_s + \mathbf{F}_s,
\end{equation}
where $p_s$, $\boldsymbol{\tau}_s$, and $\mathbf{F}_s$ denote the pressure, viscous stress tensor, and total force acting on species $s$, respectively. The force is decomposed as
\begin{equation}
    \mathbf{F}_s = \mathbf{F}_{s,\mathrm{int}} + \mathbf{F}_{s,\mathrm{ext}},
\end{equation}
where $\mathbf{F}_{s,\mathrm{int}}$ represents interspecies momentum exchange and $\mathbf{F}_{s,\mathrm{ext}}$ accounts for the possible presence of external forces. Conservation of total momentum requires
\begin{equation}
    \sum_s \mathbf{F}_{s,\mathrm{int}} = 0.
\end{equation}

In collisional systems, interspecies interactions typically drive the velocities of the species towards a common mixture velocity, given by the barycentric velocity, that is
\begin{equation} \label{eq:bary_def}
    \mathbf{u}_{\mathrm{bary}} = \frac{\sum_s \rho_s \mathbf{u}_s}{\sum_s \rho_s}.
\end{equation}

\medskip

To model plasma-like behaviour, the fluid dynamics are coupled to self-consistent electromagnetic fields generated by the evolving charge and current distributions, which are defined as
\begin{equation}
    \rho_q = \sum_s q_s \rho_s, 
    \qquad
    \mathbf{J} = \sum_s q_s \rho_s \mathbf{u}_s,
\end{equation}
respectively, where $q_s$ denotes an effective charge associated with species $s$. The electromagnetic fields are described under a quasi-static approximation, valid when electromagnetic propagation occurs on timescales much shorter than fluid evolution. In this limit, displacement current is neglected and the fields adjust instantaneously to the charge and current distributions. Accordingly, Maxwell’s equations reduce to Poisson problems for the electromagnetic potentials. The electric potential $\phi$ satisfies
\begin{equation}
    \nabla^2 \phi = -\rho_q,
\end{equation}
with electric field
\begin{equation}
    \mathbf{E} = -\boldsymbol{\nabla} \phi.
\end{equation}
The magnetic field is obtained from a magnetostatic reduction,
\begin{equation}
    \nabla^2 B_z = -(\boldsymbol{\nabla} \times \mathbf{J})_z,
\end{equation}
where a two-dimensional configuration is assumed, such that $\mathbf{B} = B_z \hat{\mathbf{z}}$. Under this assumption, $\boldsymbol{\nabla} \cdot \mathbf{B} = 0$ is identically satisfied. All equations are expressed in non-dimensional form, with permittivity and permeability absorbed into the scaling and set to unity. A derivation of the magnetic Poisson formulation is provided in \ref{sec:magnetic_poisson_derivation}. The resulting Poisson problems are solved using second-order-accurate finite differences. The coupling between charge density and electrostatic potential introduces a characteristic screening length scale, analogous to the Debye length. This scale governs the spatial extent over which charge imbalances are screened. Such parameter is defined as
\begin{equation}
    \Pi_D = \frac{\lambda_D}{L},
\end{equation}
where $\lambda_D$ is the screening length and $L$ a characteristic macroscopic length scale. $\Pi_D$ quantifies the relative importance of electrostatic screening and is used to characterise the behaviour of the coupled system.

The electromagnetic fields act on each species through the Lorentz force,
\begin{equation}
    \mathbf{F}_{s,\mathrm{ext}} = \rho_s \frac{q_s}{m_s}
    \left( \mathbf{E} + \mathbf{u}_s \times \mathbf{B} \right),
\end{equation}
where $q_s/m_s$ is the charge-to-mass ratio. In the present work, $m_s=1$ is assumed for both species, such that $q_s/m_s \equiv q_s$.

\subsection{Lattice Boltzmann formulation}

A set of particle distribution functions $f_{i,s}$ is associated with each species $s$.
The governing lattice Boltzmann equation reads
\begin{equation}
    f_{i,s}(\mathbf{x} + \mathbf{c}_i \Delta t,\, t + \Delta t) - f_{i,s}(\mathbf{x},\, t)
    = \Omega_{i,s}(\mathbf{x},\, t) + \Delta t\, Q_{i,s}(\mathbf{x},\, t),
\end{equation}
where populations stream along the discrete velocities $\mathbf{c}_i = [c_{ix},\, c_{iy}]$
of the D2Q9 lattice~\cite{LBM_Principles}, defined by
\begin{equation}
    \begin{gathered}
        c_{ix} = [\phantom{-}0,\; \phantom{-}1,\; \phantom{-}0,\; -1,\; \phantom{-}0,\;
                  \phantom{-}1,\; -1,\; -1,\; \phantom{-}1], \\
        c_{iy} = [\phantom{-}0,\; \phantom{-}0,\; \phantom{-}1,\; \phantom{-}0,\; -1,\;
                  \phantom{-}1,\; \phantom{-}1,\; -1,\; -1],
    \end{gathered}
\end{equation}
with $i \in \{0, 1, \ldots, 8\}$ and $\mathbf{x}$ denoting the spatial position.
All quantities are expressed in lattice units, where the grid size $\Delta x = |\mathbf{c}_i|\Delta t = 1$ and the time step $\Delta t = 1$.

The collision operator $\Omega_{i,s}$ relaxes the distribution functions toward a discrete equilibrium $f_{i,s}^{\mathrm{eq}}(\rho_s, \mathbf{u}_s)$, typically constructed from a second-order truncation of the Maxwell--Boltzmann distribution in standard lattice Boltzmann formulations~\cite{LBM_Principles}. In the present work, a fourth-order truncated equilibrium is employed, consistent with the adopted non-orthogonal central-moment formulation~\cite{Non_CM_1, Non_CM_2, EHD_1}; such higher-order expansion has been shown to improve numerical accuracy and stability~\cite{malaspinas2015} and is used here following established implementations~\cite{Vortex_CM}. In this framework, the distribution functions are first projected onto a non-orthogonal central-moment basis~\cite{CM_forcing_1, Non_CM_1}, where the collision step is performed via the diagonal relaxation matrix, 
\begin{equation}
\mathbf{K} = \mathrm{diag}\left[
1,\; 1,\; 1,\; 1,\;
\frac{1}{\tau_{\nu}},\; \frac{1}{\tau_{\nu}},\;
1,\; 1,\; 1
\right],
\end{equation}
where $\tau_{\nu}$ is the relaxation time associated with the shear-stress central moments, which determines the kinematic viscosity $\nu$ of each species. The post-collision populations are recovered by the inverse transformation. 

The hydrodynamic variables are obtained from the moments of the distribution functions as
\begin{gather}
    \rho_s = \sum_i f_{i,s}, \\
    \rho_s \mathbf{u}_s = \sum_i f_{i,s}\, \mathbf{c}_i + \frac{\mathbf{F}_s \Delta t}{2},
    \label{eq:force_velocity_lbm}
\end{gather}
where the half-step forcing correction in the momentum definition ensures second-order temporal accuracy in the recovery of the macroscopic momentum equation~\cite{LBM_Principles}. A Chapman--Enskog multi-scale expansion recovers the species-wise continuity and momentum equations to second order in both space and time, within the low-Mach-number regime. All forcing terms that depend on velocity are evaluated using the pre-corrected velocity at the current time step, rather than the post-corrected velocity from the previous time step. This choice is essential for numerical stability: using the post-corrected velocity can introduce spurious transverse velocity components that may grow and destabilise the simulation.

\subsubsection{Interspecies coupling strategies}

Two coupling strategies are explored in this work. The first modifies the velocity argument of the equilibrium distribution function by substituting the barycentric velocity $\mathbf{u}_{\mathrm{bary}}$ in place of the species-specific velocity, so that $f_{i,s}^{\mathrm{eq}}$ is evaluated as $f_{i,s}^{\mathrm{eq}}(\rho_s, \mathbf{u}_{\mathrm{bary}})$ for both species. No explicit interspecies force is introduced in this strategy, \textit{i.e.}\
$\mathbf{F}_{s,\mathrm{int}} = \mathbf{0}$. For an arbitrary number of interacting species, the barycentric velocity is defined by \autoref{eq:bary_def}; for the present two-species system it reduces to
\begin{equation} \label{eq:bary_two}
    \mathbf{u}_{\mathrm{bary}} = \frac{\rho_p \mathbf{u}_p + \rho_m \mathbf{u}_m}{\rho_p + \rho_m}.
\end{equation}
Prior studies coupled interacting species by combining barycentric velocity equilibria with additional collisional mechanisms~\cite{Plasma_LBM_1, Plasma_LBM_2, Plasma_LBM_3}. The present formulation isolates equilibrium-level coupling without supplementary interspecies collision operators.

The second strategy implements coupling through an explicit drag-based interspecies force, motivated by interspecies friction models in collisional plasma transport theory~\cite{Braginskii1965}, defined as
\begin{equation}
    \mathbf{F}_{s,\mathrm{int}} = \sum_{s' \ne s}
    \frac{2\rho_s \rho_{s'}}{\rho_s + \rho_{s'}}\,\nu_{ss'}\!\left(\mathbf{u}_{s'} - \mathbf{u}_s\right),
\end{equation}
where the sum runs over all species $s' \ne s$ and $\nu_{ss'}$ is the interspecies collision frequency, with units of inverse time, governing the rate of momentum exchange between species. Dimensional consistency follows from noting that the reduced-density prefactor carries units of mass density, so that its product with the relative velocity and $\nu_{ss'}$ yields a force density, in agreement with the macroscopic momentum equation. To guarantee momentum conservation, the collision frequency is taken to be symmetric, $\nu_{ss'} = \nu_{s's}$, ensuring that the drag forces constitute pairwise momentum exchange and that $\displaystyle \sum_s \mathbf{F}_{s,\mathrm{int}} = \mathbf{0}.$ The formulation generalises straightforwardly to an arbitrary number of interacting species. For the present two-species system, the interspecies force acting on species $p$ reduces to
\begin{equation}    \label{eq:drag_force}
    \mathbf{F}_{p,\mathrm{int}} = \frac{2\rho_p \rho_m}{\rho_p + \rho_m}\,\nu_{pm}
    \left(\mathbf{u}_m - \mathbf{u}_p\right),
\end{equation}
with the corresponding expression for species $m$ following by symmetry.

From an implementation standpoint, all velocities appearing in the drag forcing term are the pre-corrected velocities at the current lattice time step, evaluated prior to the half-step momentum correction used in the macroscopic velocity reconstruction (cf.\ \eqref{eq:force_velocity_lbm}). For consistency, the slip velocity used throughout this study is likewise evaluated from these pre-corrected velocities.

In contrast to the BVE approach, which prescribes interspecies coupling implicitly through the equilibrium construction, the collision-frequency drag formulation affords explicit and independent control over the rate of interspecies momentum exchange.

\section{Hydrodynamic validation of the two-species model}  \label{sec:2LB_model}

This section investigates the behaviour of two interacting species under different interspecies coupling strategies within a central-moments lattice Boltzmann framework. The behaviour of the proposed coupling framework is examined through a sequence of test cases with increasing complexity, isolating and then combining the effects of interspecies drag, spatial transport, and external forcing, in order to establish both its fundamental properties and its performance in representative flow configurations.

Conservation of individual species mass and total momentum is verified to ensure physical consistency. Both the BVE and the collision-frequency drag formulations are applied to identical initial conditions. A systematic sweep of the coupling parameter is conducted within the LBM framework to examine its relation to the effective relaxation timescale. For spatially uniform velocity configurations, slip decay is well described by an exponential behaviour governed by a simple linear recurrence relation, consistent with a first-order relaxation process characterised by a single timescale. When spatial gradients are introduced through the initial velocity field, two damping mechanisms are observed: a primary mechanism controlled by the coupling strength and a secondary mechanism arising from transport effects that are independent of the interspecies coupling. Finally, the influence of an external field is explored, demonstrating predictable steady-state balances between interspecies drag and external forcing and enabling assessment of the stability limits of the formulations. The correspondence between the two formulations seen across these tests is then established analytically, showing that the barycentric formulation coincides with the drag formulation at a single coupling strength and identifying the finite-amplitude regime in which they differ.

To further assess the formulation under non-linear, wall-bounded conditions, the lid-driven cavity problem is considered. This test introduces strong velocity gradients, recirculation zones, and solid boundaries absent from the previously examined periodic or uniform configurations, providing a stringent benchmark for verifying that the two-species coupling reproduces single-fluid behaviour without distortion.

\subsection{Conservation properties}

Mass and momentum conservation are examined in the absence of external forcing to verify the discrete conservation properties of both coupling strategies. To assess robustness with respect to species transport properties, distinct lattice kinematic viscosities are prescribed to the two species, with $\nu_p = 0.01$ and $\nu_m = 0.02$. This removes the assumption of identical viscous relaxation while leaving the interspecies coupling and force symmetries unchanged. A square periodic domain of $256 \times 256$ lattice points is used. The interspecies collision frequency is set to $\nu_{pm} = 0.01$, corresponding to a weak momentum exchange rate that ensures gradual interspecies velocity relaxation and allows conservation errors, if any, to be observed during the exchange process. Unless stated otherwise, these parameters are retained throughout the subsequent sections.

Each species is initialised with distinct densities and velocities, including sinusoidal spatial variations across the domain. At $t = 0$, we set
\begin{align}
\label{eq:initial_conditions_3p1}
    \rho_p(\mathbf{x})   &= 1.0 + 0.05 \sin(2\pi x), \nonumber \\
    u_{p,x}(\mathbf{x})  &= 0.01 + 0.006 \sin(2\pi y), \nonumber \\
    u_{p,y}(\mathbf{x})  &= 0.004 \sin(2\pi x), \nonumber \\[6pt]
    \rho_{m}(\mathbf{x}) &= 1.0 + 0.03 \cos(2\pi y), \nonumber \\
    u_{m,x}(\mathbf{x})  &= -0.012 + 0.005 \cos(2\pi y), \nonumber \\
    u_{m,y}(\mathbf{x})  &= -0.003 \sin(2\pi x).
\end{align}
All base velocities lie well within the low-Mach-number regime. The initialisation deliberately includes spatial gradients, non-zero longitudinal and transverse velocity components, and no simplifying symmetries that could mask conservation
errors; the perturbations are periodic and compatible with the boundary conditions.

\begin{figure*}[!htbp]
    \centering
    \begin{subfigure}{0.9\linewidth}
        \centering
        \includegraphics[width=\linewidth]{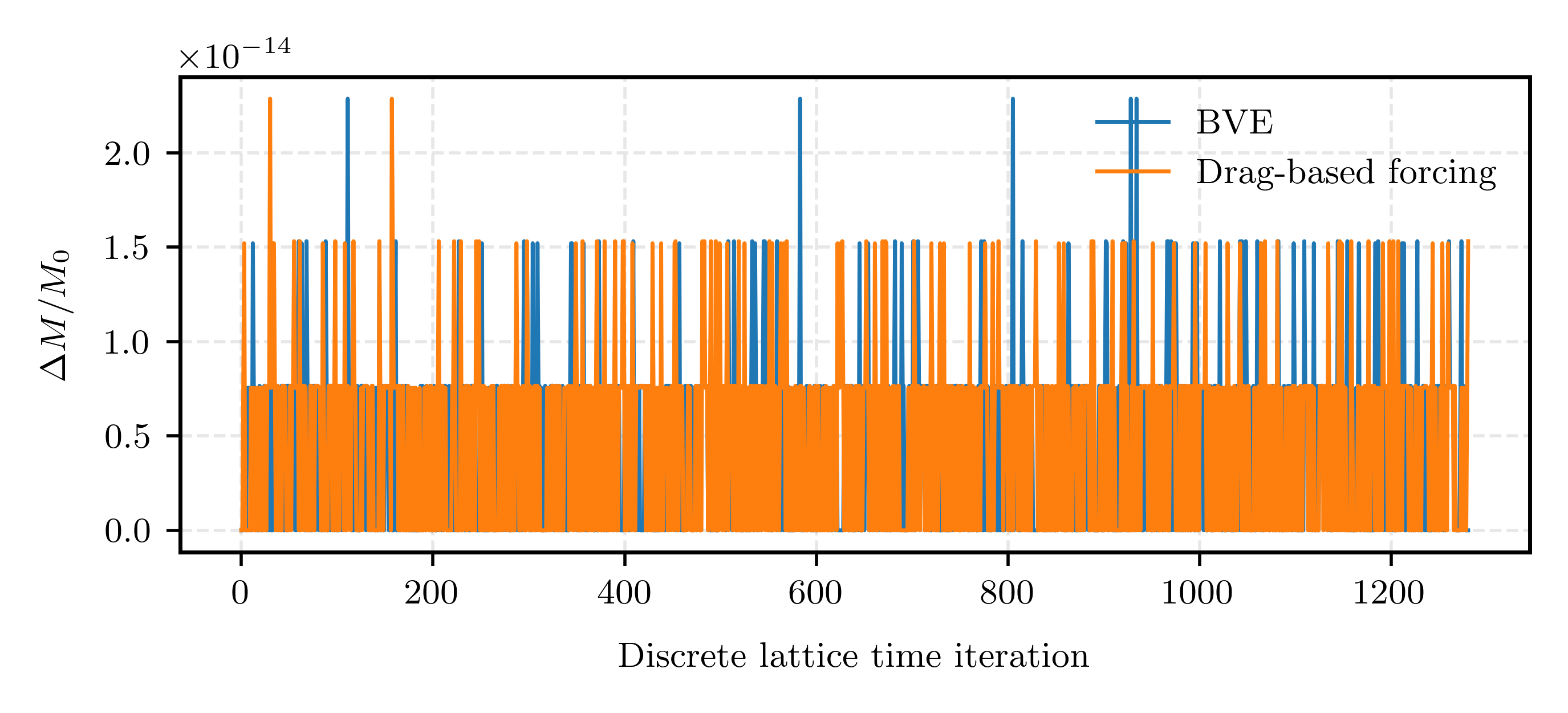}
        \caption{Normalised deviation of the total domain-integrated mass.}
        \label{fig:conservation_mass}
    \end{subfigure}

    \begin{subfigure}{0.9\linewidth}
        \centering
        \includegraphics[width=\linewidth]{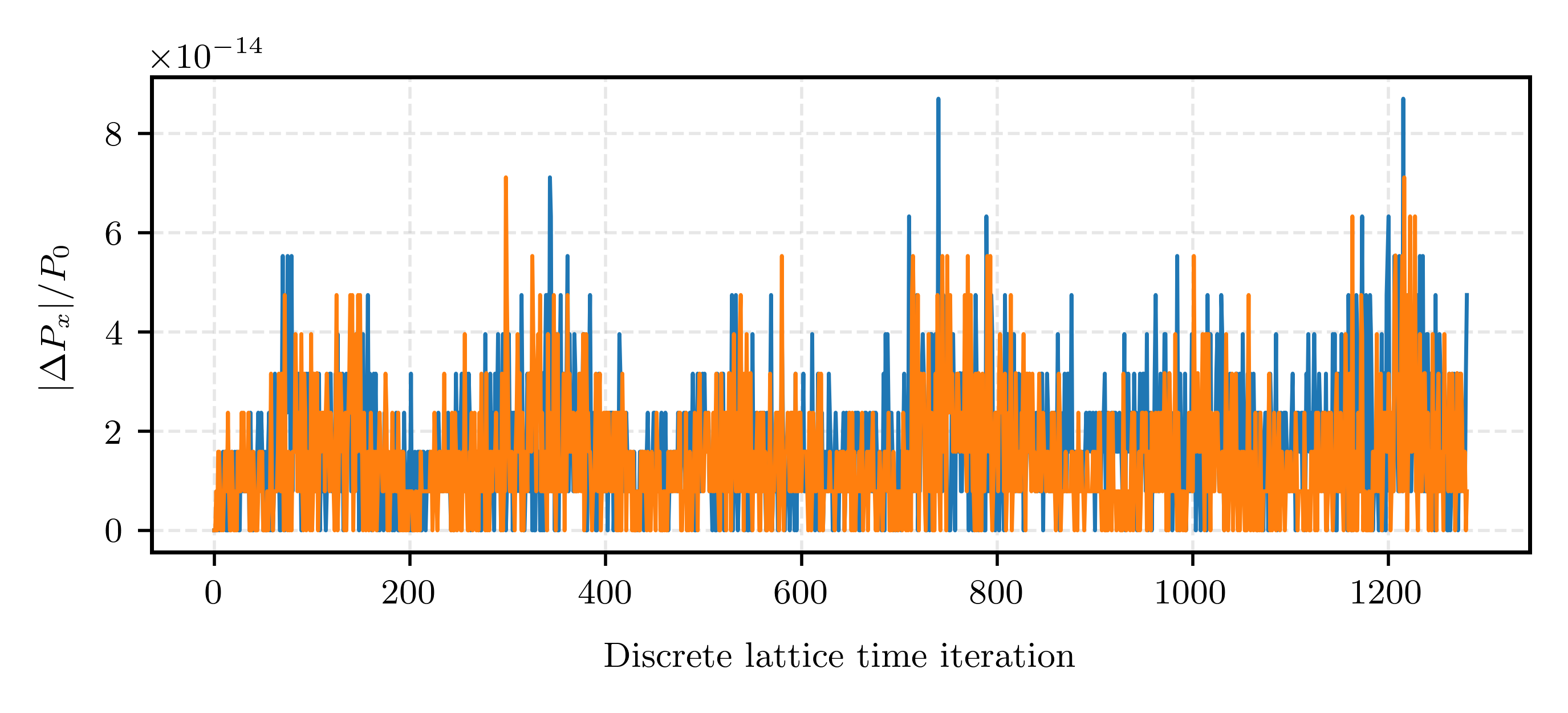}
        \caption{Normalised deviation of the total $x$-momentum.}
        \label{fig:conservation_px}
    \end{subfigure}

    \begin{subfigure}{0.9\linewidth}
        \centering
        \includegraphics[width=\linewidth]{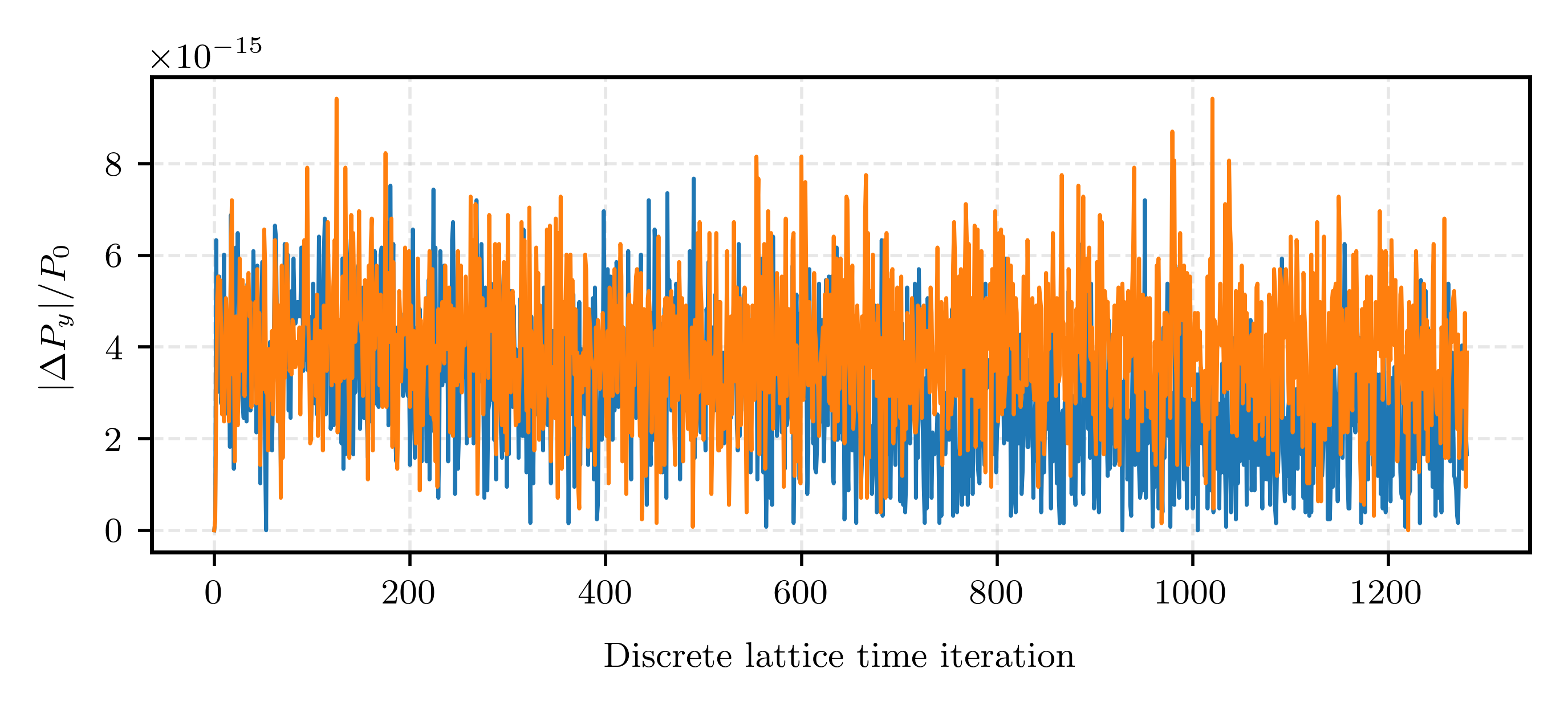}
        \caption{Normalised deviation of the total $y$-momentum.}
        \label{fig:conservation_py}
    \end{subfigure}
    \caption{Time histories of the normalised deviations of the total domain-integrated
             mass and momentum components from their respective initial values, for both
             coupling strategies.}
    \label{fig:conservation}
\end{figure*}

\autoref{fig:conservation} shows the time histories of the normalised deviations of the total mass and both momentum components, defined as
\begin{equation}
    \Delta M(t) = M(t) - M_0, \qquad
    \Delta P_{\delta}(t) = P_{\delta}(t) - P_{{\delta},0}, \quad {\delta} \in \{x, y\},
\end{equation}
where $M(t) = \sum_{\mathbf{x}}\bigl[\rho_p(\mathbf{x},t) + \rho_m(\mathbf{x},t)\bigr]$, $P_{\delta}(t) = \sum_{\mathbf{x}}\bigl[\rho_p u_{p,\delta} + \rho_m u_{m,\delta}\bigr]$, and $M_0$, $P_{\delta,0}$ denote the corresponding initial values in Equations~\eqref{eq:initial_conditions_3p1}. The simulation is advanced until the maximum slip magnitude over the domain falls to approximately $0.1\%$ of its initial value for both formulations.

For both the BVE and the collision-frequency drag methods, all three quantities remain bounded at machine precision throughout. The normalised mass deviation does not exceed $\mathcal{O}(10^{-13})$ (\autoref{fig:conservation_mass}), with the drag formulation exhibiting slightly larger transient round-off fluctuations that nonetheless remain at machine precision. The $x$-momentum deviation stays below $10^{-13}$ (\autoref{fig:conservation_px}), while the $y$-momentum deviation remains within $10^{-14}$ (\autoref{fig:conservation_py}); the (very) modest difference in magnitude between the two components reflects the asymmetry in their initialisation. Both formulations satisfy conservation to machine precision, confirming that the symmetric pairwise structure of the drag force preserves global momentum by construction, and that individual species masses have also been verified to be conserved to machine precision (not shown). These results establish the consistency of the numerical implementation before examining the dynamic differences between the two coupling strategies.

\subsection{Velocity relaxation toward the barycentric state}
\label{sec:velocity_relaxation}

This test verifies the dynamical action of each coupling operator in eliminating interspecies slip. Both species are initialised with spatially uniform but different values, with identical initial conditions used across both coupling mechanisms, so that the evolution reduces to a purely temporal response and all diagnostics collapse to time histories of the velocity fields. The same robustness setting as in the previous subsection is retained, with distinct lattice kinematic viscosities prescribed to the two species, $\nu_p = 0.01$ and $\nu_m = 0.02$. In the absence of external forcing, total momentum is conserved, and the barycentric velocity therefore remains constant in time. Slip elimination is thus equivalent to convergence of both species velocities to this fixed barycentric value.

The initial conditions are
\begin{equation}
    \rho_p = 1.5, \quad \rho_m = 1.0, \qquad
    \mathbf{u}_p = (0.015,\; 0), \quad \mathbf{u}_m = (-0.01,\; 0.005),
\end{equation}
giving an initial slip velocity $\Delta\mathbf{u} = \mathbf{u}_p - \mathbf{u}_m = (0.025,\,-0.005)$
and, from \autoref{eq:bary_two}, a barycentric velocity
\begin{equation}
    \mathbf{u}_{\mathrm{bary}}
    = \left(
        \frac{1.5 \times 0.015 + 1.0 \times (-0.01)}{2.5},\;
        \frac{1.5 \times 0 + 1.0 \times 0.005}{2.5}
      \right)
    = (0.005,\; 0.002).
\end{equation}

\begin{figure}[!htbp]
    \centering

    \begin{minipage}{0.95\linewidth}
        \centering
        \includegraphics[width=0.6\linewidth]{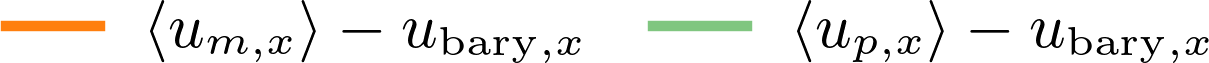}
    \end{minipage}
    
    \vspace{0.5em}
    
    \begin{minipage}{0.95\linewidth}
        \centering

        \begin{subfigure}[t]{\linewidth}
            \centering
            \includegraphics[width=0.95\linewidth]{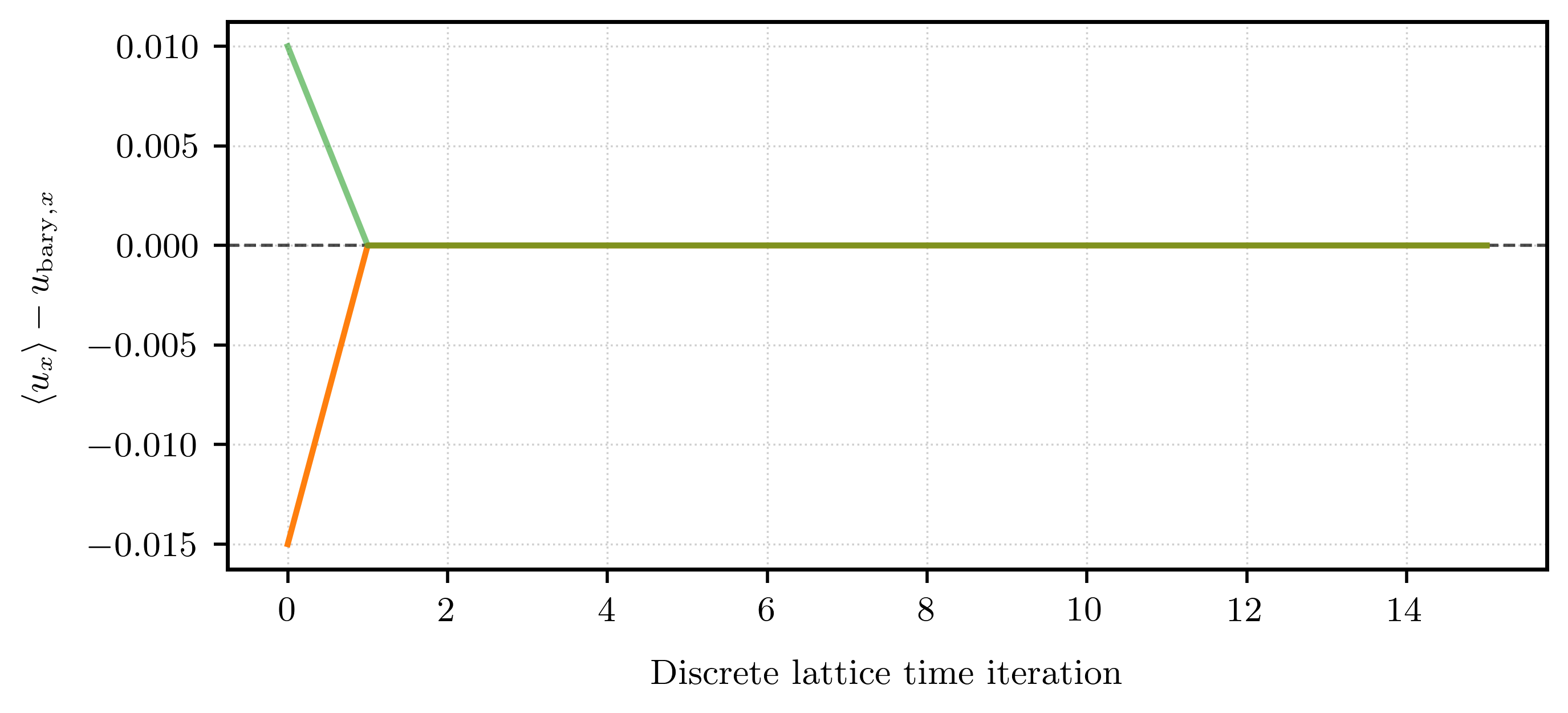}
            \caption{BVE strategy.}
            \label{fig:vel_relax_bary_eq_ux}
        \end{subfigure}

        \vspace{0.6em}

        \begin{subfigure}[t]{\linewidth}
            \centering
            \includegraphics[width=0.95\linewidth]{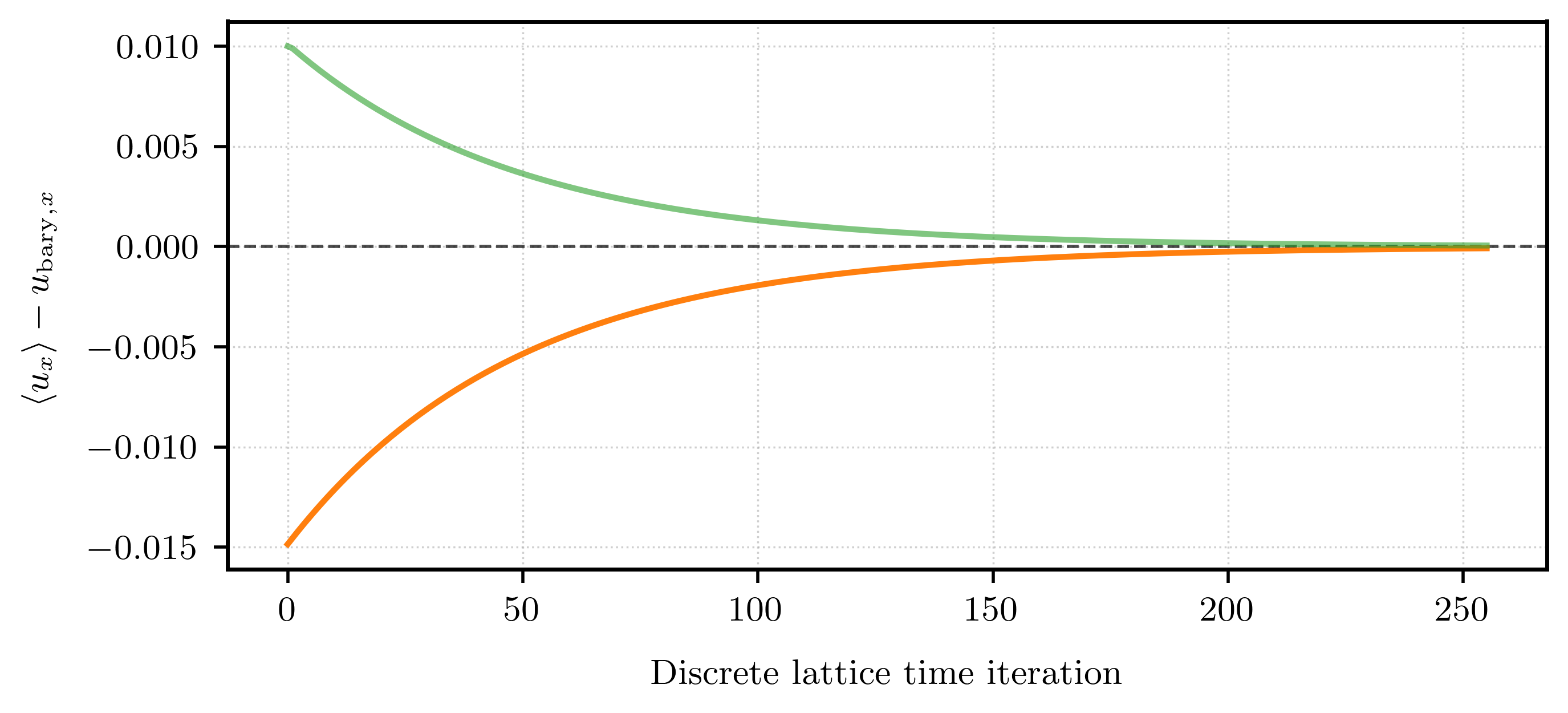}
            \caption{Drag-based strategy.}
            \label{fig:vel_relax_coll_freq_ux}
        \end{subfigure}

    \end{minipage}

    \caption{Time histories of the domain-averaged species velocities for the BVE (top)
             and drag-based (bottom) coupling strategies. The dashed line indicates the
             conserved barycentric velocity.}
    \label{fig:velocity_relaxation_comparison}
\end{figure}

\autoref{fig:velocity_relaxation_comparison} shows the time history of the $x$-component of the species velocities for both coupling strategies; the $y$-components exhibit qualitatively identical relaxation behaviour and are omitted for brevity. For the BVE strategy (\autoref{fig:vel_relax_bary_eq_ux}), both species velocities collapse to the barycentric value within a single discrete time step. This instantaneous alignment is a direct consequence of evaluating the equilibrium distribution with the shared barycentric velocity: coupling is enforced implicitly through the equilibrium construction rather than through explicit momentum exchange, and no free parameter controls the relaxation rate. For the drag-based formulation (\autoref{fig:vel_relax_coll_freq_ux}), with $\nu_{pm}$ retained at the value used in the previous subsection, relaxation is considerably more gradual. Species-specific equilibria are preserved, and the symmetric interspecies drag force drives momentum exchange at a rate set explicitly by $\nu_{pm}$. The slip magnitude reaches $\mathcal{O}(10^{-4})$ only after approximately 270 time steps.

\begin{figure}[t]
    \centering
    \includegraphics[width=\linewidth]{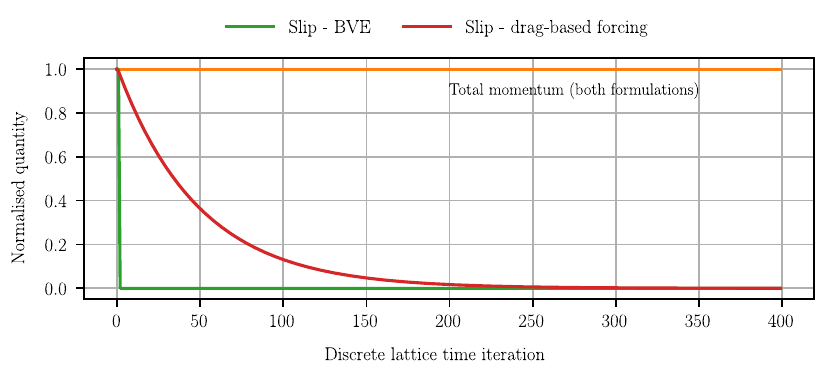}
    \caption{Normalised slip magnitude and total momentum magnitude as functions of lattice time step for both coupling formulations. All quantities are normalised by their respective initial values.}
    \label{fig:momentum_slip_relaxation_comparison}
\end{figure}

\autoref{fig:momentum_slip_relaxation_comparison} presents, for both formulations, the time evolution of the normalised slip magnitude $\Delta u_{\mathrm{mag}} = \|\Delta\mathbf{u}\| / \|\Delta\mathbf{u}_0\|$ and the normalised total momentum magnitude $P_{\mathrm{mag}} = \|\mathbf{P}\| / \|\mathbf{P}_0\|$. Normalisation by the respective initial values enables visual comparison despite the large difference in their absolute scales. The momentum curves for both formulations are indistinguishable throughout, confirming invariance of the total momentum during relaxation; since the absolute momentum and initial slip are identical for both cases, the normalisation does not suppress any physically meaningful difference.

We can conclude that both formulations drive the species velocities to the barycentric state while conserving total momentum exactly. The BVE method achieves this instantaneously by construction, whereas the drag-based formulation produces a gradual, controlled decay whose rate is governed by the collision frequency $\nu_{pm}$. The dependence of this decay rate on $\nu_{pm}$ is examined in the following section.

\subsection{Coupling-strength regimes of the collision-frequency formulation}

The relaxation dynamics of the collision-frequency drag formulation are examined as a function of the coupling parameter $\nu_{pm}$, which sets the interspecies momentum exchange rate. Distinct relaxation regimes are identified, their decay rates quantified, and the measured rates compared against an analytical prediction derived from the discrete update structure. The analysis begins with a spatially uniform configuration to isolate the action of the drag coupling, before spatial gradients are introduced to examine additional decay mechanisms arising in non-uniform systems.

\subsubsection{Slip relaxation with spatially uniform velocity}

This test is conducted with identical lattice kinematic viscosities for both species, $\nu_p = \nu_m = 0.01$. This provides a controlled baseline for isolating the dependence of the relaxation rate on $\nu_{pm}$. Since the preceding subsections have already established robustness of the formulation under viscosity asymmetry, the present choice is made for clarity of interpretation rather than necessity. Unless otherwise stated, these values are retained throughout.

\begin{figure}[h!]
    \centering
    \includegraphics[width=0.95\textwidth]{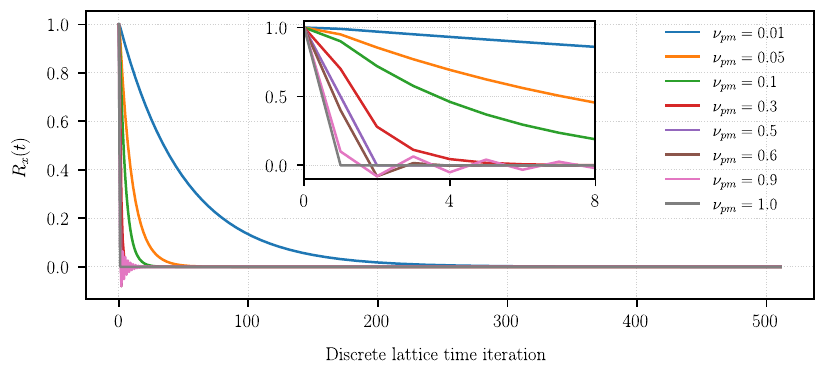}
    \caption{Normalised signed slip velocity $R_x(t)$ for the baseline uniform-density configuration at representative coupling strengths $\nu_{pm}$.}
    \label{fig:rel_velocity_sweep_baseline}
\end{figure}

The spatially uniform system is initialised as
\begin{equation}
    \rho_p = \rho_m = 1.0, \qquad
    \mathbf{u}_p = (0.02,\; 0), \qquad
    \mathbf{u}_m = (-0.02,\; 0).
\end{equation}
The coupling parameter is varied over $\nu_{pm} \in \{0.01, 0.05, 0.1, 0.3, 0.5, 0.6, 0.9, 1.0\}$, with the lower bound matching the value used in the verification sections. \autoref{fig:rel_velocity_sweep_baseline} shows the time evolution of the normalised signed $x$-component of the slip velocity,
\begin{equation}
    R_x(t) = \frac{\Delta u_x(t)}{\Delta u_x(0)}
            = \frac{u_{p,x}(t) - u_{m,x}(t)}{u_{p,x}(0) - u_{m,x}(0)},
\end{equation}
with an inset highlighting the first few time steps where the distinct relaxation regimes are most clearly distinguished.

For $\nu_{pm} < 0.5$, the slip decays monotonically to zero, with the relaxation rate increasing as $\nu_{pm} \to 0.5$; the weakest case $\nu_{pm} = 0.01$ requires the most time steps, while $\nu_{pm} = 0.5$ reaches the numerical floor within two time steps. For $\nu_{pm} > 0.5$, the slip overshoots zero and exhibits damped oscillations, with the oscillation amplitude decaying more slowly as $\nu_{pm}$ increases beyond $0.5$. The case $\nu_{pm} = 1.0$ again reaches the numerical floor after a single time step. These observations identify $\nu_{pm} = 0.5$ as the transition between monotonic and oscillatory relaxation, with $\nu_{pm} \in \{0.5, 1.0\}$ as special limiting cases.

\paragraph*{Analytical discrete relaxation model}
The relaxation regimes can be understood by analysing the discrete-time update implied by the drag formulation. For a general species pair $(s, s')$, the forcing term is
\begin{equation}
    \mathbf{F}_s = \frac{2\rho_s\rho_{s'}}{\rho_s + \rho_{s'}}\,\nu_{ss'}
    \left(\mathbf{u}_{s'} - \mathbf{u}_s\right).
\end{equation}
Under an explicit time-step update with no external forcing,
\begin{equation}
    \mathbf{u}_s(t+1) = \mathbf{u}_s(t) + \frac{\mathbf{F}_s}{\rho_s}, \qquad
    \mathbf{u}_{s'}(t+1) = \mathbf{u}_{s'}(t) + \frac{\mathbf{F}_{s'}}{\rho_{s'}}.
\end{equation}
Defining the slip $\Delta\mathbf{u}(t) = \mathbf{u}_s(t) - \mathbf{u}_{s'}(t)$ and using
$\mathbf{F}_{s'} = -\mathbf{F}_s$, the slip evolves as
\begin{equation}
    \Delta\mathbf{u}(t+1) = \lambda\,\Delta\mathbf{u}(t),
    \qquad \lambda = 1 - 2\nu_{ss'},
\end{equation}
which gives the geometric recurrence
\begin{equation}
    \Delta\mathbf{u}(t+1) = \lambda^{t+1}\,\Delta\mathbf{u}(0).
\end{equation}
The normalised slip magnitude therefore satisfies
\begin{equation}
    R_{\mathrm{mag}}(t) = \frac{\|\Delta\mathbf{u}(t)\|}{\|\Delta\mathbf{u}(0)\|}
    = |\lambda|^t,
\end{equation}
and taking the logarithm yields a linear relation in time with slope
\begin{equation}
    \alpha = \ln|\lambda| = \ln|1 - 2\nu_{ss'}|,
\end{equation}
from which the decay rate is directly read off. The sign of $\lambda$ determines the regime: $|\lambda| < 1$ ensures decay in all cases, while $\lambda < 0$ ($\nu_{ss'} > 0.5$) introduces the sign alternation responsible for the oscillatory behaviour observed in \autoref{fig:rel_velocity_sweep_baseline}.

\paragraph*{Consistency with the lattice Boltzmann reconstruction}
Within the LBM framework, the macroscopic velocity carries a half-step force correction (cf.\ \eqref{eq:force_velocity_lbm}), so the velocity entering the forcing at time $t$ is the streamed kinetic moment
\begin{equation}
    \mathbf{u}_s^{*}(t) = \frac{1}{\rho_s}\sum_i f_{i,s}(t)\,\mathbf{c}_i,
\end{equation}
prior to the half-step correction. The reconstructed macroscopic velocity is then
\begin{equation}
    \mathbf{u}_s(t+1)
    = \mathbf{u}_s^{*}(t)
    + \frac{1}{2\rho_s(t)}
      \left[
          \frac{2\rho_s(t)\rho_{s'}(t)}{\rho_s(t) + \rho_{s'}(t)}\,\nu_{ss'}
          \left(\mathbf{u}_{s'}^{*}(t) - \mathbf{u}_s^{*}(t)\right)
      \right].
\end{equation}
Defining $\Delta\mathbf{u}^{*}(t) = \mathbf{u}_s^{*}(t) - \mathbf{u}_{s'}^{*}(t)$, the corrected and streamed slips differ by $\mathcal{O}(\mathbf{F}/\rho)$, which is higher-order in the relaxation dynamics and does not alter the leading-order geometric decay. Replacing $\Delta\mathbf{u}(t)$ by $\Delta\mathbf{u}^{*}(t)$ in the recurrence therefore introduces no meaningful error, and combining the reconstruction step with the geometric recurrence of the streamed slip yields the closed-form expression
\begin{equation}
    \Delta\mathbf{u}(t+1)
    = (1 - \nu_{ss'})(1 - 2\nu_{ss'})^{t}\,\Delta\mathbf{u}^{*}(0),
\end{equation}
which relates the macroscopic slip evolution to the underlying discrete relaxation structure within the force-consistent LBM formulation.

This additional structure has implications in the strong-coupling limit; in particular, the case $\nu_{ss'} = 1$ does not lead to monotonic relaxation in the same way as in a purely explicit update, but instead yields a discrete-time sign-alternating response under equivalent formulations that do not include the time-centred velocity reconstruction.

\begin{figure}[h]
    \centering
    \includegraphics[width=0.95\linewidth]{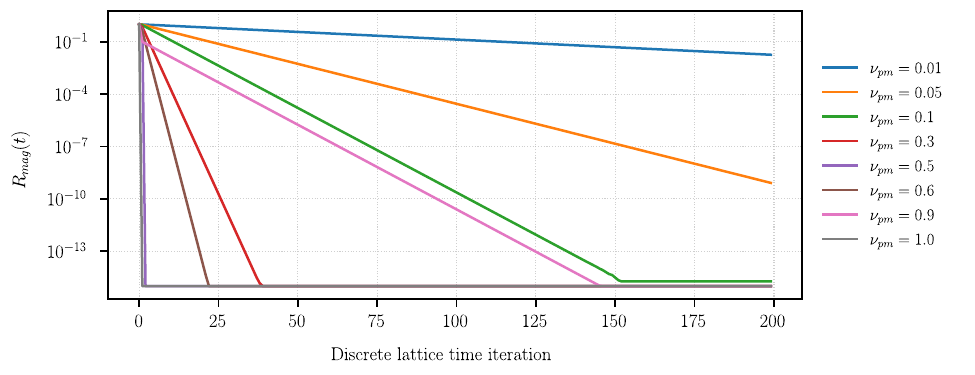}
    \caption{Normalised slip magnitude $R_{\mathrm{mag}}(t)$ on a logarithmic scale for the coupling strengths used in \autoref{fig:rel_velocity_sweep_baseline}.}
    \label{fig:rel_velocity_mag_log_baseline}
\end{figure}

\paragraph*{Validation}
\autoref{fig:rel_velocity_mag_log_baseline} shows the time evolution of $R_{\mathrm{mag}}(t)$ on a logarithmic scale, confirming the approximately linear behaviour predicted by the analytical model.

To validate the prediction quantitatively, $\ln R_{\mathrm{mag}}(t)$ is fitted to a linear model $at + b$ over two complementary windows: the full time series from $t = 0$, and the restricted series $t \ge 1$ that isolates the regime governed directly by the geometric recurrence. The distinction arises because the half-step force correction modifies the initial update at $t = 0$ relative to the subsequent recurrence. The results in \autoref{tab:decay_fit_512_combined} demonstrate a clear separation between the two fitting regimes. Including $t = 0$, the relative error ranges from $0.03\%$ to $2.1\%$; restricting to $t \ge 1$ reduces this to at most $8.3 \times 10^{-3}\%$, and to far smaller values for most cases. The residual error when including $t = 0$ is consistent with the initial-step modification introduced by the half-step force correction. The larger errors at intermediate $\nu_{pm}$ (\textit{e.g.}\ $\nu_{pm} = 0.6$) reflect the more rapid decay of $R_{\mathrm{mag}}$, which reduces the number of well-resolved time steps available for fitting before the numerical floor is reached. The comparable errors for $\nu_{pm} = 0.1$ and $\nu_{pm} = 0.9$ reflect the symmetry of the amplification factor $|1 - 2\nu_{pm}|$, which is identical for these two values. The limiting cases $\nu_{pm} = 0.5$ and $\nu_{pm} = 1.0$ are consistent with the closed-form prediction: for $\nu_{pm} = 0.5$ the recurrence factor vanishes, eliminating the slip in two steps; for $\nu_{pm} = 1.0$ the reconstruction factor $(1 - \nu_{pm})$
eliminates it in one.

\begin{table}[H]
\centering
\caption{Fitted exponential decay parameters for the normalised slip magnitude on a $512^2$ grid. The fitted slope $a$ is obtained from linear fits of $\ln R_{\mathrm{mag}}(t)$; relative errors are computed with respect to the analytical prediction $\alpha$. Results are shown both including and excluding the initial time step.}
\begin{tabular}{|c|c||c|c||c|c|}
\hline
\multirow{2}{*}{$\nu_{pm}$} & \multirow{2}{*}{$\alpha$ (theory)}
& \multicolumn{2}{c||}{Including $t=0$}
& \multicolumn{2}{c|}{Excluding $t=0$ ($t \ge 1$)} \\
\cline{3-6}
 & & $a$ (fit) & Error (\%) & $a$ (fit) & Error (\%) \\
\hline
0.01 & $-0.020203$ & $-0.020197$ & $0.029$ & $-0.020203$ & $4.04\times10^{-12}$ \\
0.05 & $-0.105361$ & $-0.105329$ & $0.030$ & $-0.105361$ & $5.35\times10^{-12}$ \\
0.10 & $-0.223144$ & $-0.222877$ & $0.119$ & $-0.223144$ & $1.20\times10^{-10}$ \\
0.30 & $-0.916291$ & $-0.912905$ & $0.370$ & $-0.916289$ & $1.46\times10^{-4}$  \\
0.60 & $-1.609438$ & $-1.600558$ & $0.552$ & $-1.609572$ & $8.35\times10^{-3}$  \\
0.90 & $-0.223144$ & $-0.227848$ & $2.108$ & $-0.223144$ & $1.79\times10^{-10}$ \\
\hline
\end{tabular}
\label{tab:decay_fit_512_combined}
\end{table}

In the spatially uniform configuration, the analytical model accurately predicts a
geometric decay of the interspecies slip governed by $|1 - 2\nu_{pm}|$, with the
transition at $\nu_{pm} = 0.5$ separating monotonic and oscillatory regimes. For the strongest drag couplings considered, namely $\nu_{pm}=0.5$ and $\nu_{pm}=1.0$, the evolution is observationally similar to that of BVE, with the species velocities rapidly converging to a common value. No formal equivalence is established at this stage.

\subsubsection{Slip relaxation with spatially varying velocity}

Spatial gradients are introduced to examine their influence on the slip relaxation
dynamics. The domain is initialised as
\begin{equation}
    \rho_p = \rho_m = 1.0, \qquad
    u_{p,x} = 0.01\sin\!\left(\frac{2\pi y}{N_Y}\right), \quad u_{p,y} = 0, \qquad
    u_{m,x} = -0.01\sin\!\left(\frac{2\pi y}{N_Y}\right), \quad u_{m,y} = 0,
\end{equation}
where $N_Y$ is the number of lattice points in the $y$-direction. The density is uniform while the $x$-velocity varies sinusoidally in $y$; the anti-symmetric initialisation produces a zero barycentric velocity and a purely slip-driven initial state.

Two normalised diagnostics characterise the relaxation. The pointwise slip ratio,
\begin{equation}
    R_{\mathrm{pt}}(t) = \frac{\Delta u_x(\bar{x}, \bar{y}, t)}{\Delta u_x(\bar{x}, \bar{y}, 0)},
\end{equation}
is evaluated at the representative point $(\bar{x}, \bar{y}) = (N_X/2,\, N_Y/4)$, which corresponds to a maximum of the initial slip profile and provides a non-zero signal for tracking the signed local relaxation. The root-mean-square slip ratio,
\begin{equation}
    R_{\mathrm{RMS}}(t)
    = \frac{\sqrt{\langle(\Delta u_x(t))^2 + (\Delta u_y(t))^2\rangle}}
           {\sqrt{\langle(\Delta u_x(0))^2 + (\Delta u_y(0))^2\rangle}},
\end{equation}
where $\langle\cdot\rangle$ denotes spatial averaging, characterises the global decay of the slip field. Simulations are performed for $\nu_{pm} \in \{0.1, 0.2, \ldots, 1.0\}$.

\begin{figure}[h]
    \centering
    \includegraphics[width=0.95\textwidth]{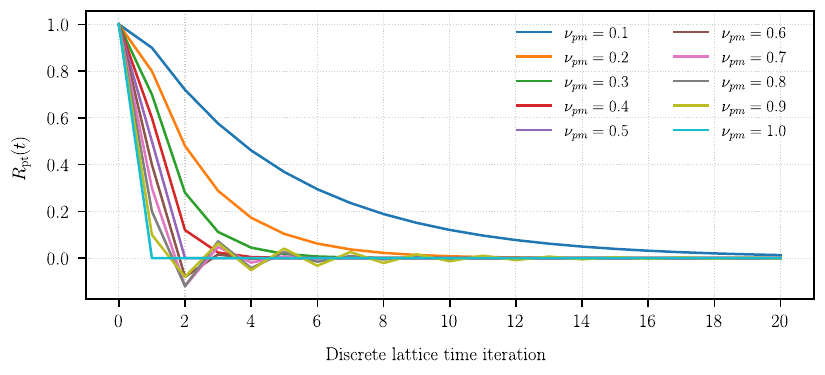}
    \caption{Signed pointwise slip ratio $R_{\mathrm{pt}}(t)$ at the representative location $(N_X/2,\, N_Y/4)$. Coupling strengths $\nu_{pm} \le 0.5$ exhibit monotonic relaxation; $\nu_{pm} > 0.5$ exhibit alternating-sign behaviour, confirming persistence of the discrete-time regime boundary.}
    \label{fig:spatial_pointwise_classifier}
\end{figure}

\autoref{fig:spatial_pointwise_classifier} shows $R_{\mathrm{pt}}(t)$ for all coupling strengths. The regime structure identified in the uniform case is fully preserved: for $\nu_{pm} < 0.5$ the slip decays monotonically; at $\nu_{pm} = 0.5$ it collapses in two time steps; for $\nu_{pm} > 0.5$ it alternates in sign at each step; and for $\nu_{pm} = 1.0$ it vanishes in a single step. The local amplification factor $1 - 2\nu_{pm}$ continues to determine the signed relaxation behaviour regardless of the spatial structure of the velocity field.

\begin{figure}[h]
    \centering
    \begin{subfigure}{0.95\linewidth}
        \centering
        \includegraphics[width=\linewidth]{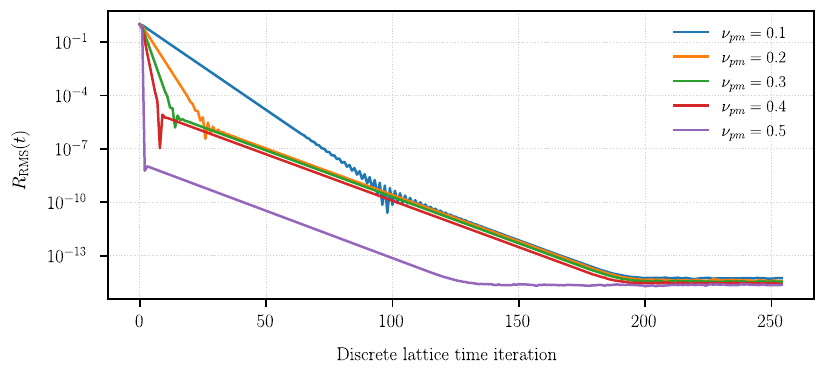}
        \caption{$\nu_{pm} \le 0.5$: monotonic relaxation regime.}
        \label{subfig:rms_low_regime}
    \end{subfigure}

    \vspace{0.5em}

    \begin{subfigure}{0.95\linewidth}
        \centering
        \includegraphics[width=\linewidth]{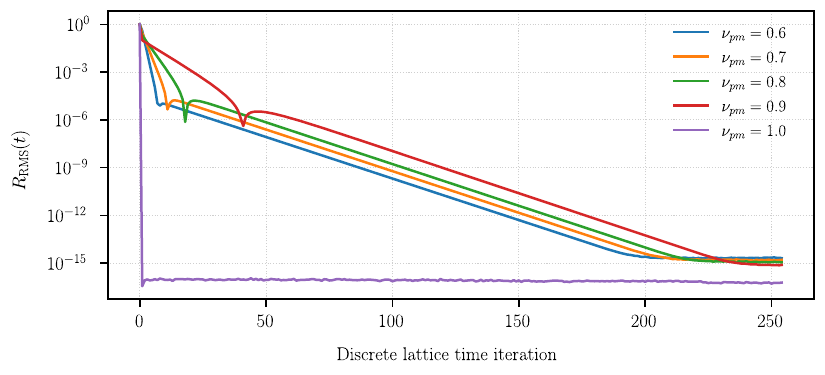}
        \caption{$\nu_{pm} > 0.5$: oscillatory (alternating-sign) relaxation regime.}
        \label{subfig:rms_high_regime}
    \end{subfigure}

    \caption{Normalised RMS slip $R_{\mathrm{RMS}}(t)$ on a logarithmic scale for the sinusoidal initial slip field. All cases display a primary $\nu_{pm}$-dependent decay followed by a secondary, nearly $\nu_{pm}$-independent tail that carries the residual to machine precision.}
    \label{fig:spatial_rms_regimes}
\end{figure}

\autoref{fig:spatial_rms_regimes} shows $R_{\mathrm{RMS}}(t)$ on a logarithmic scale, separated into the monotonic (\autoref{subfig:rms_low_regime}) and oscillatory (\autoref{subfig:rms_high_regime}) regimes. Unlike the uniform case, which follows a single exponential decay, the spatially varying case displays two distinct decay stages separated by a crossover point. The primary stage reduces $R_{\mathrm{RMS}}$ by at least five orders of magnitude; a secondary, slower stage then carries the residual slip to the numerical floor. In the monotonic regime, small fluctuations appear in $R_{\mathrm{RMS}}$ near the crossover, becoming less pronounced as $\nu_{pm} \to 0.5$; the oscillatory regime exhibits a smooth approach to the crossover with only a mild overshoot before the secondary stage begins.

The fitted primary and secondary decay slopes are reported in \autoref{tab:rms_slopes}
alongside the theoretical prediction $\alpha = \ln|1 - 2\nu_{pm}|$. The primary slopes are in good agreement with the theory, though less precise than in the uniform case owing to the influence of the crossover transition on the fitting window. The secondary slopes are nearly independent of $\nu_{pm}$, remaining approximately constant across all tested values, which indicates that the secondary decay is governed by spatial transport rather than interspecies drag. The special cases $\nu_{pm} = 0.5$ and $\nu_{pm} = 1.0$ again arise as limiting behaviours: at $\nu_{pm} = 0.5$ the primary stage collapses within a single time step so no primary slope can be extracted, while at $\nu_{pm} = 1.0$ the slip reaches the numerical floor immediately and neither slope is accessible.

\begin{table}[h!]
\centering
\caption{Fitted decay parameters for the normalised RMS slip. The slopes $a_1$ and $a_2$ correspond to linear fits of $\ln R_{\mathrm{RMS}}(t)$ over the primary and secondary decay windows, respectively. The theoretical prediction $\alpha = \ln|1-2\nu_{pm}|$ applies to the primary regime.}
\begin{tabular}{|c|c|c|c|}
\hline
$\nu_{pm}$ & $\alpha$ (theory) & $a_1$ (primary) & $a_2$ (secondary) \\
\hline
0.1 & $-0.223144$ & $-0.223925$ & $-0.119966$ \\
0.2 & $-0.510826$ & $-0.507549$ & $-0.120371$ \\
0.3 & $-0.916291$ & $-0.892830$ & $-0.120382$ \\
0.4 & $-1.609438$ & $-1.496619$ & $-0.120408$ \\
0.5 & ---         & ---         & $-0.122555$ \\
0.6 & $-1.609438$ & $-1.552167$ & $-0.120504$ \\
0.7 & $-0.916291$ & $-0.947022$ & $-0.120610$ \\
0.8 & $-0.510826$ & $-0.551604$ & $-0.120816$ \\
0.9 & $-0.223144$ & $-0.251792$ & $-0.120702$ \\
\hline
\end{tabular}
\label{tab:rms_slopes}
\end{table}

The fundamental coupling regimes identified in the uniform case persist under spatially varying velocity. The drag formulation continues to reproduce the analytically predicted primary relaxation behaviour, while spatial transport introduces a slower, parameter-independent secondary decay stage that dominates once the interspecies slip has been reduced to a sufficiently small residual.

\subsection{Response to external forcing}

The previous tests examined the intrinsic relaxation behaviour of the coupling formulations in the absence of external forcing. Here, a sustained constant electric field is introduced to drive the system and probe the response of each formulation under steady-state and transient conditions. The two species carry opposite electric charges of equal magnitude, with species $p$ positively charged and species $m$ negatively charged; both species are assigned equal mass for simplicity. The electric field drives the two species in opposite directions, generating interspecies slip. The drag formulation damps this slip through explicit momentum exchange, while the BVE formulation suppresses it implicitly through the shared equilibrium velocity. The following tests examine the steady-state slip produced by each formulation and the stability limits under increasing field amplitude.

\subsubsection{Linear response of the mixture}

Both formulations are tested under a weak imposed electric field. The domain is initialised with spatially uniform density and zero velocity,
\begin{equation}
    \rho_p = \rho_m = 1.0, \qquad \mathbf{u}_p = \mathbf{u}_m = \mathbf{0},
\end{equation}
and the electric field is prescribed as
\begin{equation}
    E_x(y) = E_0 \sin\!\left(\frac{2\pi y}{N_Y}\right),
\end{equation}
with $E_0 = 10^{-4}$. The sinusoidal profile drives the species in opposite directions along $x$, producing a structured slip field. Since the two species have equal mass and equal charge magnitude, the electric field induces an anti-symmetric velocity response, $u_{m,x} = -u_{p,x}$, so the interspecies slip satisfies $\Delta u_x = 2u_{p,x}$.

\begin{figure}[h]
    \centering
    \includegraphics[width=0.95\linewidth]{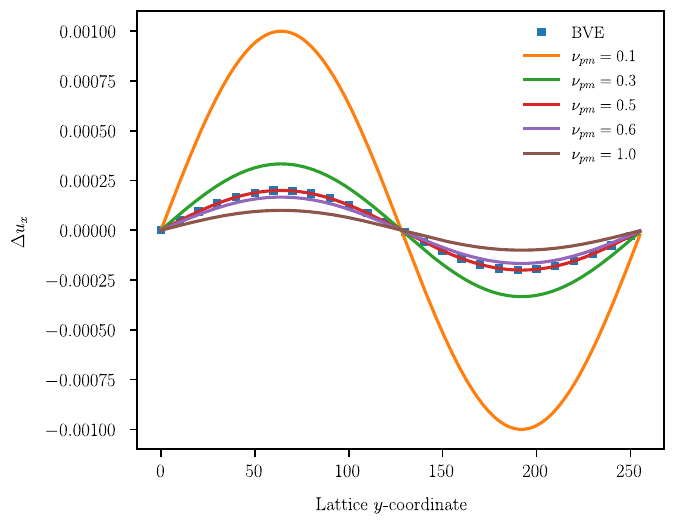}
    \caption{Steady-state slip profile $\Delta u_x = u_{p,x} - u_{m,x}$ along the midline $x = N_X/2$ for the BVE formulation and for the drag formulation at several values of $\nu_{pm}$.}
    \label{fig:linear_forcing}
\end{figure}

\autoref{fig:linear_forcing} shows the steady-state slip profile $\Delta u_x = u_{p,x} - u_{m,x}$ along the midline $x = N_X/2$ for the drag formulation at $\nu_{pm} \in \{0.1, 0.3, 0.5, 0.6, 1.0\}$ and for the BVE formulation. For the drag formulation, the slip amplitude decreases monotonically with $\nu_{pm}$, reflecting stronger interspecies coupling at higher collision frequencies. The steady-state slip amplitude can be estimated analytically by balancing the external electric force against the interspecies drag. For the symmetric configuration ($\rho_p = \rho_m = \rho$), the force balance on species $p$ reads
\begin{equation}
    \rho E_x + \frac{2\rho_p\rho_m}{\rho_p + \rho_m}\,\nu_{pm}\left(u_{m,x} - u_{p,x}\right) = 0.
\end{equation}
Substituting the anti-symmetry condition $u_{m,x} = -u_{p,x}$ and simplifying yields
\begin{equation}
    u_{p,x} = \frac{E_x}{2\nu_{pm}},
\end{equation}
so that the peak species velocity and slip amplitude satisfy
\begin{equation} \label{eq:electric_forcing_analytical}
    u_{\max} = \frac{E_0}{2\nu_{pm}}, \qquad
    (\Delta u_x)_{\max} = \frac{E_0}{\nu_{pm}}.
\end{equation}
This relation accurately reproduces the velocity amplitudes observed in \autoref{fig:linear_forcing}.

The BVE formulation produces a steady-state slip amplitude that is observationally indistinguishable from the $\nu_{pm} = 0.5$ drag case. This indicates that, under steady external forcing, the BVE formulation behaves as an intermediate-strength drag coupling, consistent with the equivalence observed in the relaxation tests of the previous section.

\subsubsection{Stability limits under increasing forcing amplitude}

Using the same initial configuration, the electric field amplitude $E_0$ is progressively increased to identify the stability limits of each formulation. The instability onset is defined by the velocity criterion
\begin{equation}
    \max |u_{s,\delta}| > 0.1,
\end{equation}
beyond which the lattice Mach number approaches unity and the simulation departs irreversibly from the low-Mach regime. Inverting \autoref{eq:electric_forcing_analytical} provides an analytical estimate of the field amplitude at which this threshold would be reached under steady conditions; transient velocity overshoots can, however, trigger the instability criterion before the steady state is attained.

For $\nu_{pm} \le 0.5$, the measured stability limits agree closely with the analytically predicted steady-state thresholds. The BVE formulation exhibits a stability limit comparable to the drag formulation at $\nu_{pm} = 0.5$, consistent with their equivalent steady-state slip amplitudes. For $\nu_{pm} > 0.5$, the measured limits fall below the analytical predictions because transient velocity overshoots trigger the instability criterion before the steady state is reached. Two representative cases illustrate this behaviour: for $\nu_{pm} = 0.6$, the analytical prediction gives $E_{0,\max} = 0.12$ while the measured threshold is $E_{0,\max} \approx 0.11$; for $\nu_{pm} = 0.8$, the prediction gives $E_{0,\max} = 0.16$ while the measured value is $E_{0,\max} \approx 0.14$. The magnitude of the transient overshoot grows with $\nu_{pm}$, explaining the progressively earlier onset of instability at stronger coupling. These thresholds are specific to the present forcing configuration and initialisation; different spatial forcing profiles or initial gradients would yield different values.

The case $\nu_{pm} = 1.0$ is exceptional: its single-step slip elimination suppresses transient overshoots entirely, so the measured stability threshold coincides with the analytical prediction $E_{0,\max} = 0.2$.

Taken together, the linear response and stability tests highlight the distinct behaviour of the two formulations under externally driven conditions. The drag formulation provides explicit control over the relaxation rate through $\nu_{pm}$, allowing the interspecies slip to be damped either more slowly or more rapidly than the BVE formulation. The BVE approach, by contrast, exhibits a more rigid response to external forcing, with its effective coupling strength fixed at the equivalent of $\nu_{pm} = 0.5$.

\subsection{Theoretical equivalence of the drag and BVE couplings}

Both the intrinsic relaxation tests and the forced-response tests above indicate that the BVE coupling reproduces the drag coupling at $\nu_{pm} = 0.5$. Here we account for this correspondence analytically. Regarding each coupling as a per-step update of the species momenta, the friction force of \autoref{eq:drag_force} for the drag formulation, and the shared barycentric equilibrium velocity of \autoref{eq:bary_two} for the BVE formulation, we show that the two updates become identical at $\nu_{pm} = \tfrac{1}{2}$.

Over a single time step the drag force injects its full momentum into each
species, so the species velocity updates as
\begin{equation}
    \mathbf{u}_s' = \mathbf{u}_s + \frac{\mathbf{F}_s}{\rho_s}
    = \mathbf{u}_s + \frac{2\rho_p\rho_m}{(\rho_p + \rho_m)\,\rho_s}\,
      \nu_{pm}\,(\mathbf{u}_{s'} - \mathbf{u}_s).
    \label{eq:drag_update}
\end{equation}
Taking the difference of the two species updates, the combination
$\dfrac{2\rho_p\rho_m}{\rho_p + \rho_m}\big(\rho_p^{-1} + \rho_m^{-1}\big) = 2$
removes the density dependence and the slip obeys the closed recurrence
\begin{equation}
    \Delta\mathbf{u}' = (1 - 2\nu_{pm})\,\Delta\mathbf{u}.
    \label{eq:slip_map}
\end{equation}
This is the same factor $(1 - 2\nu_{pm})$ found in the relaxation tests: the slip decays monotonically for $\nu_{pm} < 0.5$ and alternates in sign for $\nu_{pm} > 0.5$. It vanishes at $\nu_{pm} = \tfrac{1}{2}$, where the update \autoref{eq:drag_update} drives the momentum slip to zero in one step. The measured slip collapses one step later: the reported velocity is the equilibrium value $\mathbf{u}_s + \tfrac{1}{2}\mathbf{F}_s/\rho_s$, which reflects the momentum of the preceding step and so registers the zeroed slip only at the following one, this is the two-step collapse observed at $\nu_{pm} = 0.5$.

Setting $\nu_{pm} = \tfrac{1}{2}$ in \autoref{eq:drag_update} and simplifying,
each species update reduces to
\begin{equation}
    \mathbf{u}_s' = \mathbf{u}_s
        + \frac{\rho_{s'}}{\rho_p + \rho_m}\,(\mathbf{u}_{s'} - \mathbf{u}_s)
        = \frac{\rho_p\mathbf{u}_p + \rho_m\mathbf{u}_m}{\rho_p + \rho_m}
        = \mathbf{u}_b ,
    \label{eq:drag_bary}
\end{equation}
so both species are mapped onto the barycentric velocity in a single step. This is exactly the velocity that the BVE coupling assigns to each species by construction (\autoref{eq:bary_two}). At $\nu_{pm} = \tfrac{1}{2}$ the two couplings therefore perform the same momentum update, and the drag formulation at this value is identical to the BVE coupling at the level of the species momenta. This is the analytical basis for the equivalence inferred from the relaxation and forced-response tests.

The equivalence of \autoref{eq:drag_bary} holds for the first moment alone. The two couplings feed the interspecies momentum into the higher central moments differently, and it is there that they separate. In the non-orthogonal central-moment formulation \cite{Non_CM_1}, a body force is introduced by enriching the first-order central moments \cite{CM_forcing_1}, so that the drag force enters as
\begin{equation}
    k_x = \tfrac{1}{2}F_x, \qquad k_y = \tfrac{1}{2}F_y,
    \label{eq:force_moment}
\end{equation}
which are absent in the BVE formulation ($k_x = k_y = 0$). Since $F \sim \nu_{pm}\,\Delta u$, this is a first-order, $O(\Delta u)$ difference between the schemes, but it cancels in the momentum. When the central moments are transformed back to raw moments before streaming, the force in $k_x$ recombines with the half-force already carried in the equilibrium velocity $U_x = u_x + \tfrac{1}{2}F_x/\rho$ to give the full momentum injection,
\begin{equation}
    \rho\,u_x' = k_x + \rho\,U_x = \rho\,u_x + F_x,
    \label{eq:mom_recon}
\end{equation}
which at $\nu_{pm} = \tfrac{1}{2}$ equals $\rho\,u_{b,x}$. The BVE formulation reaches the same $\rho\,u_{b,x}$ with $k_x = 0$ by assigning the equilibrium velocity to $u_b$ directly. Both schemes therefore deliver identical momenta, and the apparent first-order difference vanishes.

The force moments survive only in the second-order (stress) moment, where the back-transformation multiplies them by the velocity,
\begin{equation}
    r_{xx} - r_{yy} = (k_{xx} - k_{yy}) + 2 U_x k_x - 2 U_y k_y + \rho\,(U_x^2 - U_y^2),
    \label{eq:stress_recon}
\end{equation}
so their contribution is $2 U_x k_x - 2 U_y k_y = U_x F_x - U_y F_y \sim O(\Delta u^2)$. The velocity weighting costs an additional factor of $\Delta u$, demoting the first-order moment difference to a second-order stress difference; the BVE formulation, with $k_x = k_y = 0$, carries no such term. The two couplings therefore coincide as
first-moment operators and diverge only at second order in the slip, through the frictional stress that the drag formulation deposits and the BVE reset does not.

\begin{figure}[h]
    \centering
    \includegraphics[width=0.6\linewidth]{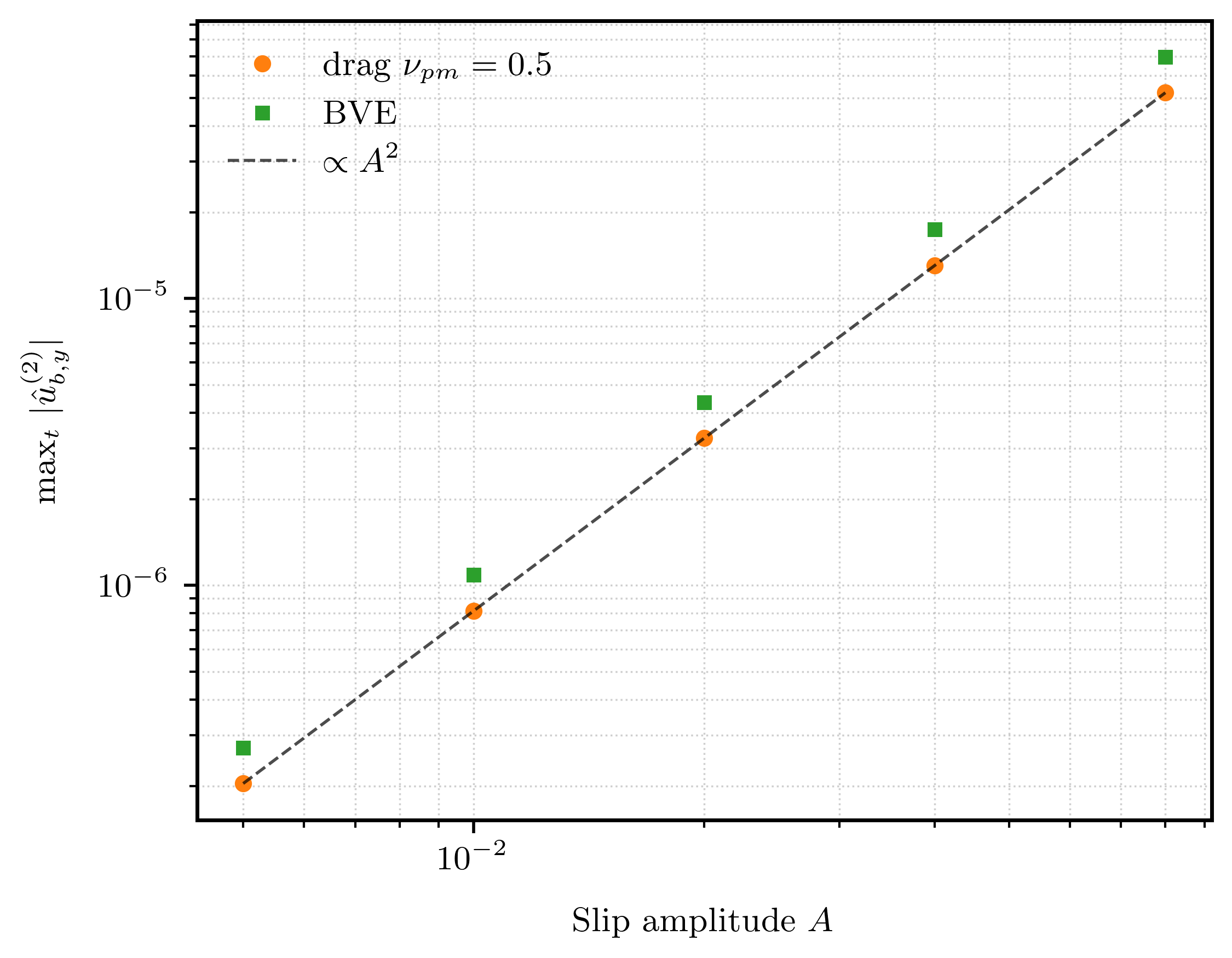}
    \caption{Peak transverse velocity of the mixture against slip amplitude $A$ for the drag ($\nu_{pm} = 0.5$) and BVE couplings. Both grow as $A^2$ (dashed line), so the difference between the two couplings grows as $A^2$ as well.}
    \label{fig:bary_divergence}
\end{figure}

The difference between the two couplings grows as $(\Delta u)^2$ (\autoref{fig:bary_divergence}). It is negligible when the slip is small, which is why the relaxation and forced-response tests found the two indistinguishable, and appears only at finite amplitude, where it stays a small fraction of the flow.

Which coupling is more appropriate depends on the physics. The extra term carried by the drag formulation is the work the friction force does on the moving fluid, which the BVE reset does not represent. If the coupling is a real friction of finite strength, the drag formulation is the more complete and BVE drops a small physical term; if the aim is only the fully coupled limit, the parameter-free BVE is the simpler choice and the dropped term is the difference measured here. In both cases the two agree exactly for the momentum and differ only at second order in the slip.

\subsection{Lid-driven cavity: consistency in the single-fluid limit}

The lid-driven cavity provides a stringent test of the formulation in a non-linear, wall-bounded configuration, combining strong velocity gradients, recirculation zones, and solid boundaries absent from the periodic domains considered previously. Both species are initialised with equal densities and zero velocity. A lid velocity of $U_{\mathrm{lid}} = 0.01$ is imposed, and regularised wet-node boundary conditions~\cite{regularised_BC} are applied on all walls, with the no-slip condition enforced on the three stationary walls and the prescribed velocity on the moving lid. Simulations are performed on a $256 \times 256$ grid. The Reynolds number, $\mathrm{Re} = \frac{U_{\mathrm{lid}} L}{\nu}$, varies as $\mathrm{Re} \in \{100, 400, 1000\}$, with $L=256$.

\begin{figure}[!htbp]
    \centering
    \begin{subfigure}[t]{0.49\columnwidth}
        \centering
        \includegraphics[width=\linewidth]{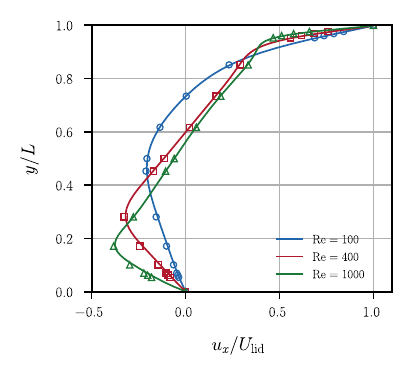}
        \caption{$u_x$ along $x = L/2$.}
        \label{fig:ldc_ux}
    \end{subfigure}
    \hfill
    \begin{subfigure}[t]{0.49\columnwidth}
        \centering
        \includegraphics[width=\linewidth]{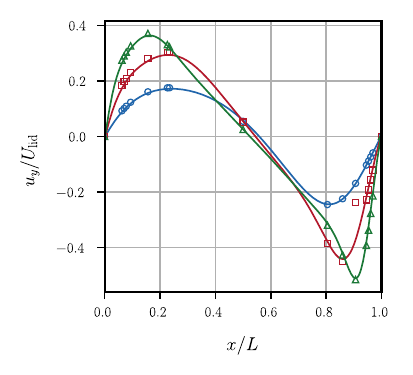}
        \caption{$u_y$ along $y = L/2$.}
        \label{fig:ldc_uy}
    \end{subfigure}
    \caption{Centreline velocity profiles for the lid-driven cavity at
             $\mathrm{Re} \in \{100, 400, 1000\}$ obtained by the present model (lines) are compared against the reference data
             of Ghia \textit{et al.}~\cite{LDC_reference} (symbols).}
    \label{fig:ldc_validation}
\end{figure}

The collision frequency is set to $\nu_{pm} = 1.0$, for which the drag formulation recovers the exact single-fluid limit while retaining the interspecies coupling mechanism. Results from the mixture velocity are compared to the centreline profiles of Ghia \textit{et al.}~\cite{LDC_reference}: $u_x$ along the vertical centreline and $u_y$ along the horizontal centreline (\autoref{fig:ldc_validation}). The computed profiles agree closely with the reference data across all Reynolds numbers, with no observable systematic deviation. Despite the presence of two dynamically evolved species and an active interspecies coupling mechanism, the formulation reproduces the single-fluid solution without introducing spurious diffusion, bias, or anisotropy. This agreement in a non-linear, wall-bounded setting confirms that the coupling formulation remains consistent beyond the periodic configurations examined previously; the extension to asymmetric initial conditions, which would probe different physical regimes, is left for future work.

\section{Electromagnetic extension via Poisson-based field coupling}    \label{sec:2LB_2Poisson_model}

Building upon the results shown in Section \ref{sec:2LB_model}, the present section introduces an electromagnetic extension in which the two species are treated as carriers of equal and opposite charge. This enables the construction of charge and current densities from the species distributions, which act as sources for Poisson-based solvers used to compute the electric potential and magnetic field. The Poisson equations are discretised using the standard second-order five-point finite difference stencil. The resulting formulation provides a two-way coupling between the fluid dynamics and the electromagnetic response.

The verification of this extension is carried out in three stages. First, the Poisson solvers are validated in a stand-alone setting using canonical charge distributions, ensuring correct reproduction of both mode-resolved and spatial solution behaviour. Next, the quasi-static electric and magnetic couplings are examined within the lattice Boltzmann framework under controlled benchmark conditions, isolating their respective contributions and confirming consistency with the expected system response. Finally, the behaviour of the fully coupled system is investigated as the electrostatic screening length decreases, resulting in progressively fewer lattice points resolving this scale, thereby highlighting its influence on numerical stability and perturbation dynamics.

\subsection{Numerical verification of the Poisson solver}

The accuracy and robustness of the Poisson solvers are verified through two complementary test cases. The first consists of a sinusoidal charge distribution initialised in a periodic domain, for which an exact analytical solution exists, enabling direct assessment of numerical accuracy and convergence behaviour. The second is a localised charge distribution, which excites a broad spectrum of spatial modes and serves to evaluate the solver’s ability to reproduce the expected smooth, spatially decaying response to a concentrated source in physical space.

Together, these tests provide a comprehensive verification of the solver, covering both spectral correctness and spatial response characteristics. The following subsections present the results of these two cases.

\subsubsection{Eigenmode verification using a periodic sinusoidal test}

To verify the correctness of the Poisson solvers under controlled conditions, a periodic sinusoidal eigenmode is employed as a benchmark problem. In this configuration, the sinusoidal field retains the same spatial pattern under the Laplacian operator, forming an eigenmode that results in an exact analytical relationship between the source term and the resulting potential. The spatial coordinates are normalised by the domain length $L$. This normalised coordinate system is adopted here for convenience in the standalone Poisson solver validation. Subsequent coupled simulations use lattice units consistent with the LBM formulation. The charge density is initialised as
\begin{equation}
q(x,y) = (k_x^2 + k_y^2)\,\sin(k_x x)\sin(k_y y),
\end{equation}
where $k_x = k_y = 2\pi/L$ are the wavenumbers corresponding to a single-mode perturbation in each direction. This corresponds to the analytical solution
\begin{equation}
    \phi(x,y) = \sin(k_x x)\sin(k_y y).
\end{equation}
Under the Laplacian operator, this field satisfies
\begin{equation}
\nabla^2 \phi = -(k_x^2 + k_y^2)\phi,
\end{equation}
such that the governing Poisson equation is exactly satisfied by construction. This provides a stringent test of the numerical implementation, as the solver is expected to recover the prescribed eigenmode with high accuracy.

\begin{figure}[h!]
    \centering
    \begin{subfigure}{0.48\textwidth}
        \centering
        \includegraphics[width=\linewidth]{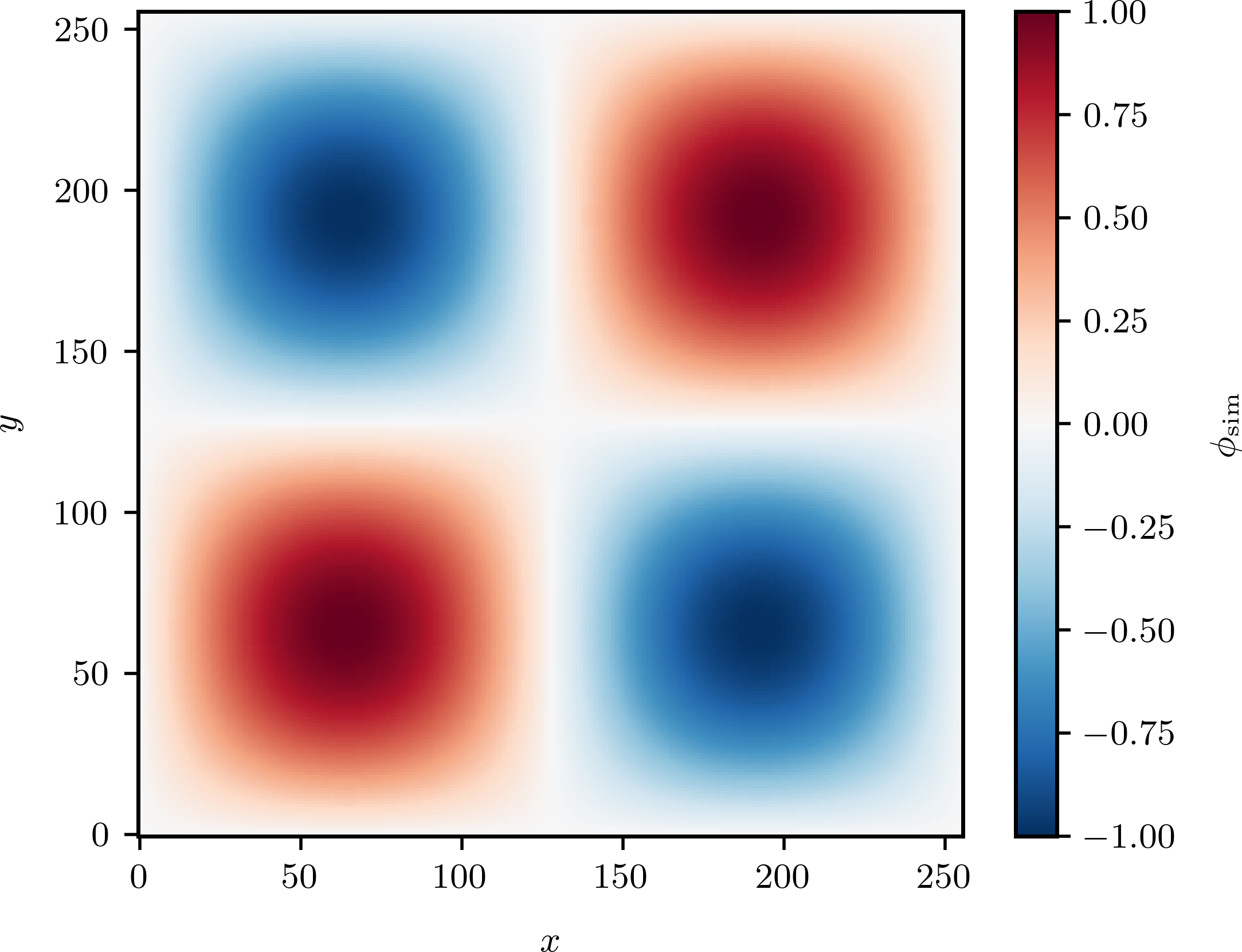}
        \caption{Simulated potential $\phi$.}
        \label{subfig:phi_sim}
    \end{subfigure}
    \hfill
    \begin{subfigure}{0.45\textwidth}
        \centering
        \includegraphics[width=\linewidth]{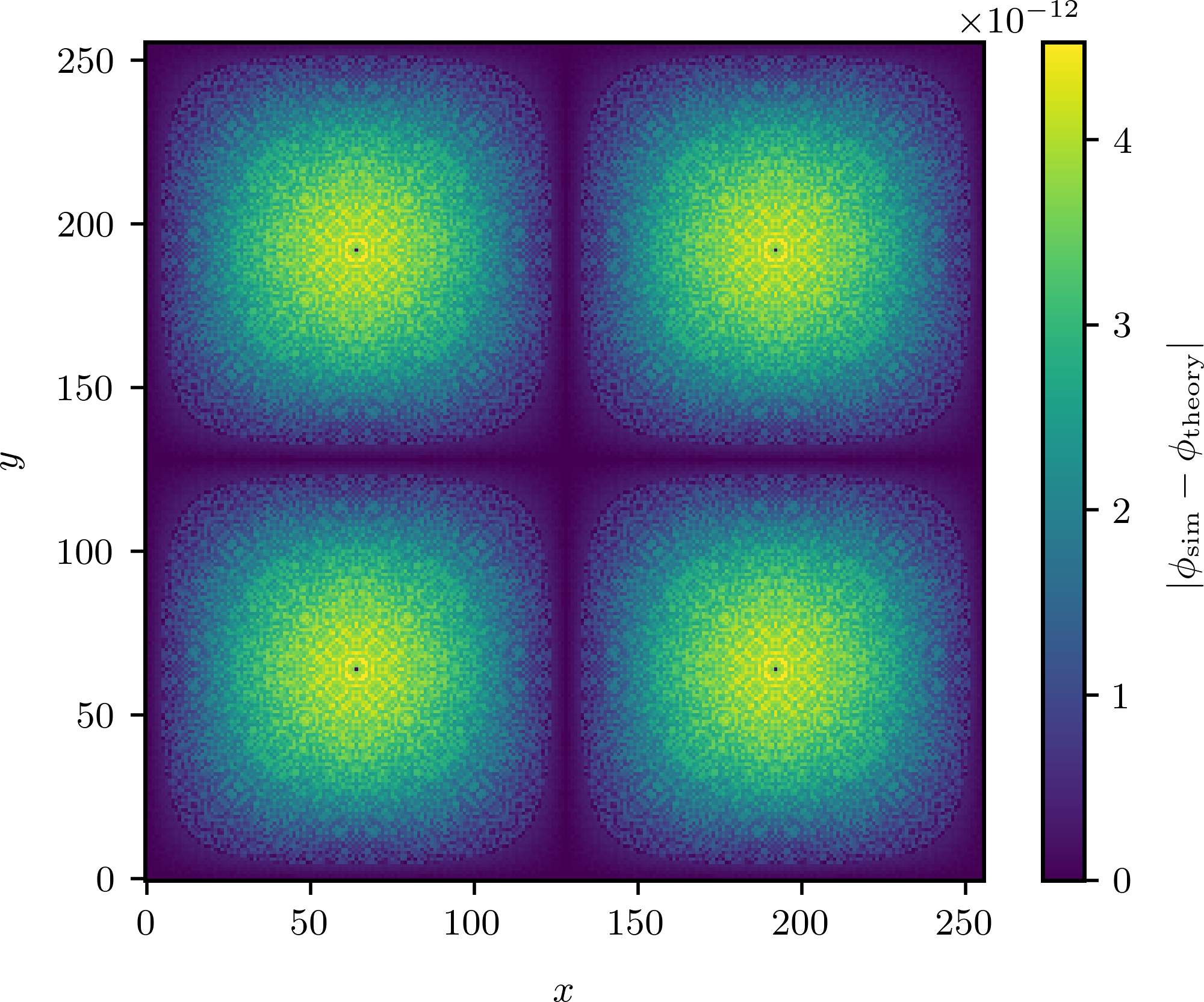}
        \caption{Absolute error in $\phi$.}
        \label{subfig:phi_error}
    \end{subfigure}
    \caption{Periodic sinusoidal eigenmode verification of the Poisson solver.}
    \label{fig:poisson_sinusoidal}
\end{figure}

\autoref{fig:poisson_sinusoidal} shows the numerical solution for the potential field alongside the absolute error with respect to the analytical solution. In \autoref{subfig:phi_sim}, the recovered field reproduces the prescribed eigenmode, matching the spatial pattern of the initialised charge density. The corresponding error field in \autoref{subfig:phi_error} represents the absolute difference between the analytical and numerical solutions, with magnitudes on the order of $10^{-12}$ across the domain, indicating near machine-precision agreement. For this case ($256\times256$), the Poisson solver converges to a tolerance of $10^{-10}$, which is sufficient to ensure accurate recovery of the eigenmode.

To quantify the observed agreement and assess grid-dependent convergence, an error metric is introduced. The relative $L_2$-norm error in $\phi$ is defined as
\begin{equation}
    L_2^{\mathrm{rel}}(\phi) = \frac{\sqrt{\langle (\phi_{\mathrm{num}} - \phi_{\mathrm{exact}})^2 \rangle}} {\sqrt{\langle \phi_{\mathrm{exact}}^2 \rangle}},
\end{equation}
where $\langle \cdot \rangle$ denotes the spatial average over the computational domain. \autoref{tab:poisson_convergence_phi} presents the grid convergence behaviour of the Poisson solver. Given the use of a second-order central difference discretisation, second-order accuracy is expected. The table reports the relative $L_2$-norm error in $\phi$, as defined above, across grid resolutions from $32$ to $256$. The observed order of accuracy is consistently second order, computed between successive refinements, confirming that the numerical implementation achieves the expected convergence behaviour, which is also typical of the lattice Boltzmann method~\cite{LBM_Principles}.

\begin{table}[h!]
\centering
\caption{Grid convergence of the periodic sinusoidal eigenmode test showing second-order accuracy of the Poisson solver.}
\begin{tabular}{|c|c|c|c|}
\hline
$N$ & $\Delta x$ & $L_2^{\mathrm{rel}}(\phi)$ & Order of accuracy \\
\hline
32  & 0.03125000 & 3.218964e-03 & --- \\
64  & 0.01562500 & 8.035777e-04 & 2.0021 \\
128 & 0.00781250 & 2.008218e-04 & 2.0005 \\
256 & 0.00390625 & 5.020092e-05 & 2.0001 \\
\hline
\end{tabular}
\label{tab:poisson_convergence_phi}
\end{table}

The sinusoidal eigenmode test confirms that the Poisson solvers accurately reproduce the expected analytical solution and recover the correct spectral behaviour of the Laplacian operator. In combination with the observed grid convergence, this verifies both the correctness of the implementation and the expected numerical accuracy of the discretisation.

\subsubsection{Response to a localised charge distribution}

To further assess the robustness of the Poisson solvers beyond the eigenmode-based verification, a localised charge distribution is considered. Unlike the sinusoidal test, this configuration does not correspond to a single mode and therefore produces a more general spatial response. The resulting solution is expected to show a smooth potential field with a clear localised peak and gradual variation away from the source. The charge distribution $q$ is initialised as a two-dimensional Gaussian centred at $(x_0, y_0) = (0.5, 0.5)$ with standard deviation $\sigma = 0.08$, given by
\begin{equation}
q(x,y) = \exp\left[-\frac{(x-x_0)^2 + (y-y_0)^2}{2\sigma^2}\right].
\end{equation}

\begin{figure}[h!]
    \centering

    \begin{subfigure}{0.48\textwidth}
        \centering
        \includegraphics[width=\linewidth]{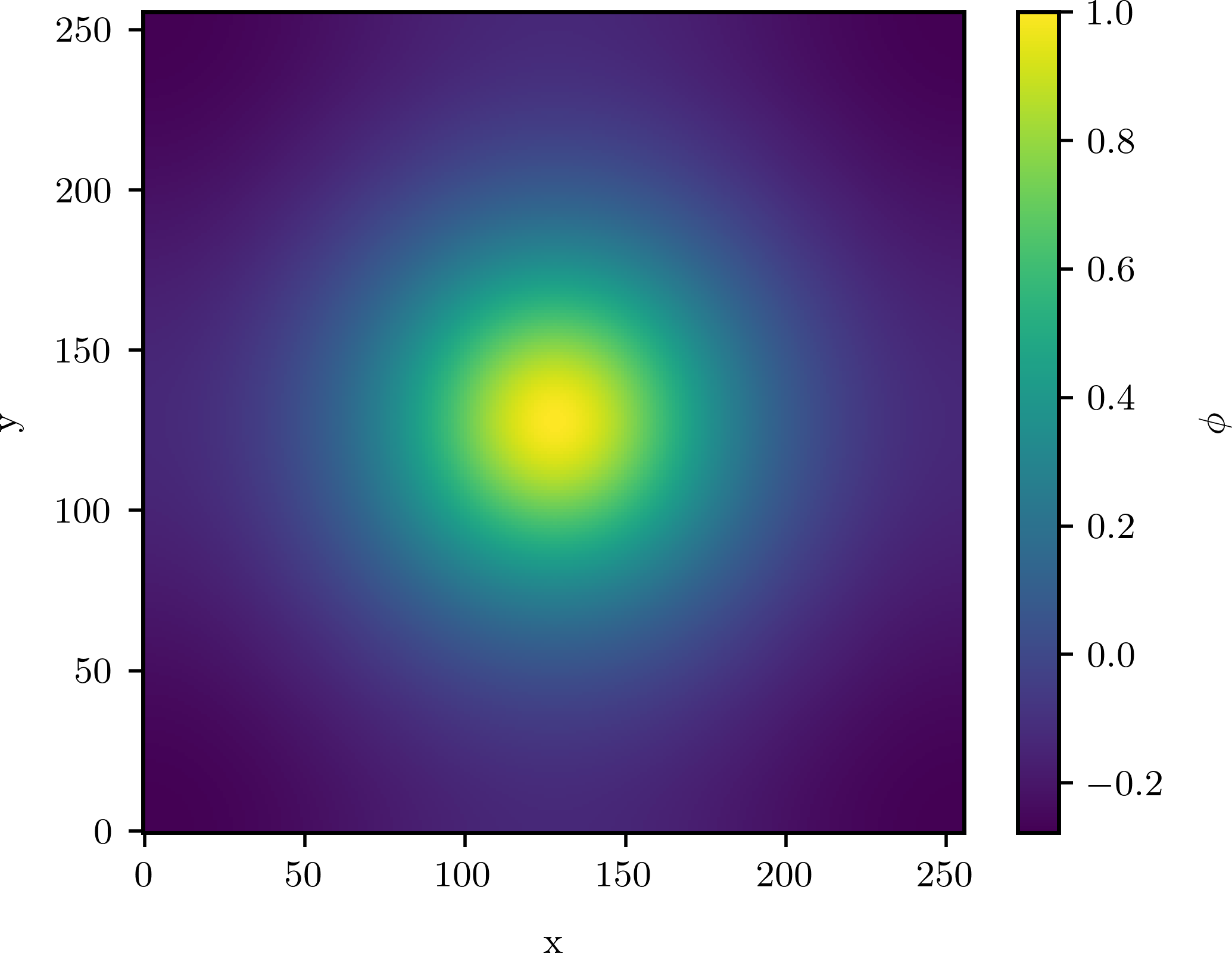}
        \caption{$\phi$ field}
        \label{subfig:phi_gauss_sim}
    \end{subfigure}
    \hfill
    \begin{subfigure}{0.48\textwidth}
        \centering
        \includegraphics[width=\linewidth]{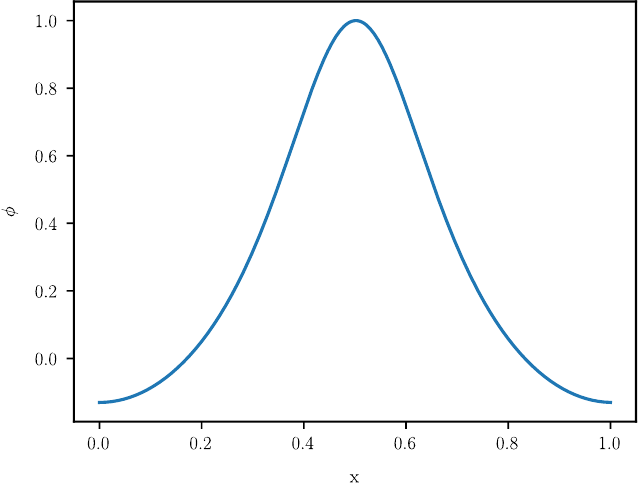}
        \caption{Centreline profile of $\phi$}
        \label{subfig:phi_gauss_line}
    \end{subfigure}

    \caption{Poisson solver response to a localised Gaussian charge distribution in a periodic domain.}
    \label{fig:poisson_gaussian}
\end{figure}

\autoref{fig:poisson_gaussian} shows the numerical solution for the potential field corresponding to the imposed Gaussian charge distribution. The solution exhibits a smooth, symmetric response centred at the location of the charge, with no evidence of spurious oscillations or anisotropic artefacts, consistent with the expected behaviour of the Poisson operator in a periodic domain. The centreline profile (\autoref{subfig:phi_gauss_line}) further confirms a smooth Gaussian-like decay away from the source, without oscillations or grid-induced distortions.

\subsection{Validation of the quasi-static electric Poisson-LBM coupling}

To validate the coupled Poisson-LBM formulation, the evolution of a small-amplitude perturbation about a homogeneous, charge-neutral base state is considered. This setup isolates the role of the quasi-static electric coupling in the full two-species Poisson–LBM system by restricting attention to the linear regime. The magnetic forcing term is treated separately in an analogous analysis, where it replaces the electric forcing contribution in the momentum balance. This separation is performed for clarity and validation convenience. Both effects can act simultaneously in the full model and retain the same linear structure.

A two-species system with an antisymmetric sinusoidal density perturbation is considered, coupled through an electric field obtained from the Poisson solver. Under linearisation about the uniform state and Fourier decomposition, the dynamics reduce to a single evolution equation for the charge density perturbation $\hat{\rho}_q(t)$. The resulting linear dynamics take the form of a damped harmonic oscillator governing the charge density perturbation $\hat{\rho}_q(t)$,
\begin{equation}
    \partial_t^2 \hat{\rho}_q + \gamma\,\partial_t \hat{\rho}_q + \omega_0^2\,\hat{\rho}_q = 0,
\end{equation}
with
\begin{equation}
    \gamma = 2\nu_{pm} + \nu k^2, \qquad
    \omega_0^2 = k^2 c_s^2 + 2q^2,
\end{equation}
where $\nu_{pm}$ is the interspecies collision frequency, $\nu$ is the kinematic viscosity, $c_s$ is the lattice sound speed, $q$ is the effective charge magnitude, and $k$ is the perturbation wavenumber. The dynamics are characterised by a damped frequency given by
\begin{equation}
    \omega_d = \sqrt{\omega_0^2 - \left(\frac{\gamma}{2}\right)^2},
\end{equation}
which determines the oscillation timescale of the system when the response is oscillatory. The corresponding oscillation period is given by
\begin{equation}
    T = \frac{2\pi}{\omega_d}.
\end{equation}
The full derivation of this reduced form is provided in \ref{sec:phi_LB_derivation}. The restoring term $\omega_0^2$ contains contributions from both the pressure response ($k^2 c_s^2$) and the electrostatic coupling ($2q^2$), while the damping term $\gamma$ arises from interspecies momentum exchange and viscous dissipation. The resulting dynamics therefore represent a coupled electrohydrodynamic relaxation process.

We consider a regime where viscous and interspecies damping are reduced in order to isolate the influence of the electrostatic coupling arising from the Poisson solver, with the acoustic contribution retained as a fixed baseline in the dispersion relation. The damping mechanisms are not explicitly analysed in this section. The initial conditions correspond to a small-amplitude antisymmetric sinusoidal perturbation imposed on a homogeneous base state,
\begin{equation}
\rho_p = 1 + 0.01 \sin\left(k x\right), \qquad
\rho_m = 1 - 0.01 \sin\left(kx\right),
\end{equation}
with both species initialised at rest,
\begin{equation}
\mathbf{u}_p = \mathbf{u}_m = 0,
\end{equation}
where $k = 2\pi/N_X$ is the wavenumber of a single-mode perturbation across the domain. The simulation is performed on a $256^2$ periodic lattice. The velocity perturbations described in the linear analysis arise dynamically from the imposed density gradient.

The test is performed by varying the effective charge parameter over the range $q = 0.01, 0.02, \ldots, 0.06$, while keeping all other parameters fixed. The interspecies collision frequency is set to $\nu_{pm} = 6 \times 10^{-4}$, and the kinematic viscosity is $\nu = 0.04$ in lattice units. For the chosen domain and perturbation mode, the acoustic contribution to the restoring term, $k^2 c_s^2$, remains constant, while the electrostatic contribution $2q^2$ varies with $q$. Over the selected range, the electrostatic term dominates the variation in the restoring frequency, with the ratio $(2q^2)/(k^2 c_s^2)$ increasing monotonically with $q$. The relative contributions of the acoustic and electrostatic terms can be estimated from the magnitudes of $k^2 c_s^2$ and $2q^2$. For the present configuration, $k^2 c_s^2 \sim \mathcal{O}(10^{-4})$. At the lowest value $q = 0.01$, the electrostatic contribution $2q^2 \approx 2 \times 10^{-4}$ is of the same order, indicating comparable contributions. As $q$ increases, $2q^2$ grows to $\mathcal{O}(10^{-3})$, and the electrostatic term increasingly dominates the restoring frequency. The damping rate $\gamma = 2\nu_{pm} + \nu k^2 \approx 1.2 \times 10^{-3}$ remains small compared to the restoring frequency. For $q = 0.01$, this gives $\gamma/(2\omega_0) \approx 0.03$, with the ratio decreasing further for larger $q$. The viscous contribution $\nu k^2$ is several orders of magnitude smaller than the interspecies term and is therefore negligible. Consequently, the system operates in a weakly damped regime, and the observed variation in oscillation behaviour is primarily governed by the electrostatic contribution arising from the Poisson solver.

\begin{figure}[h]
    \centering
    \includegraphics[width=0.75\linewidth]{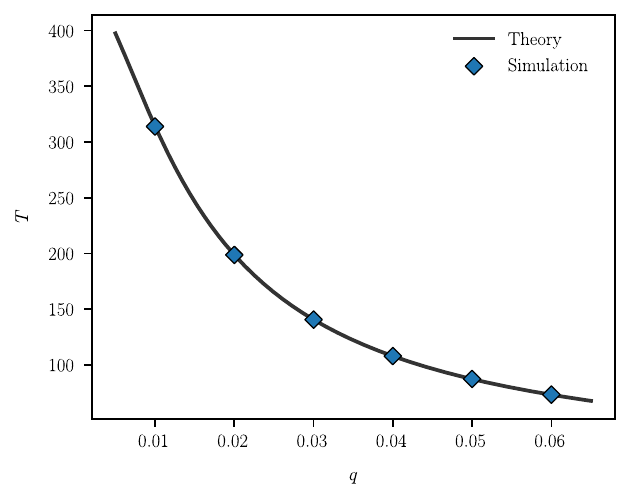}
    \caption{Oscillation period $T$ as a function of the charge parameter $q$. Simulation results (markers) are compared against the analytically predicted dependence obtained from the linearised Poisson-LBM model.}
    \label{fig:T_vs_q}
\end{figure}

\autoref{fig:T_vs_q} shows the oscillation period $T$ as a function of the charge parameter $q$, comparing simulation results with the analytical prediction. Excellent agreement is observed across the entire range, with the period decreasing as the electrostatic restoring strength increases. The results capture the full non-linear dependence of $T$ on $q$, indicating that both the magnitude and scaling of the electrostatic contribution are correctly reproduced within the coupled Poisson--LBM framework. In particular, the monotonic decrease in $T$ reflects the increasing dominance of the $2q^2$ term over the constant acoustic contribution $k^2 c_s^2$. The relative error between simulation and analytical prediction, computed as $|T_{\mathrm{sim}} - T_{\mathrm{theory}}| / T_{\mathrm{theory}}$, remains within the range $10^{-4}$ to $10^{-3}$ across the tested range of $q$, further supporting the quantitative agreement observed.

Simulations were also performed for higher charge values ($q = 0.07, 0.08$), for which the system exhibited numerical instability. This behaviour is consistent with a loss of resolution of the Debye length as $q$ increases. As the characteristic Debye length decreases with increasing charge strength, it eventually becomes under-resolved by the lattice, leading to inaccuracies in the computed electrostatic field and subsequent instability in the coupled dynamics. This indicates that the stable regime identified here corresponds to configurations in which the electrostatic length scales are adequately resolved. A more systematic interpretation of this behaviour is provided in the following subsection through the introduction of a dimensionless Debye length, which characterises the resolution requirements of the coupled Poisson-LBM system.

\begin{figure}[h]
    \centering
    \includegraphics[width=0.75\linewidth]{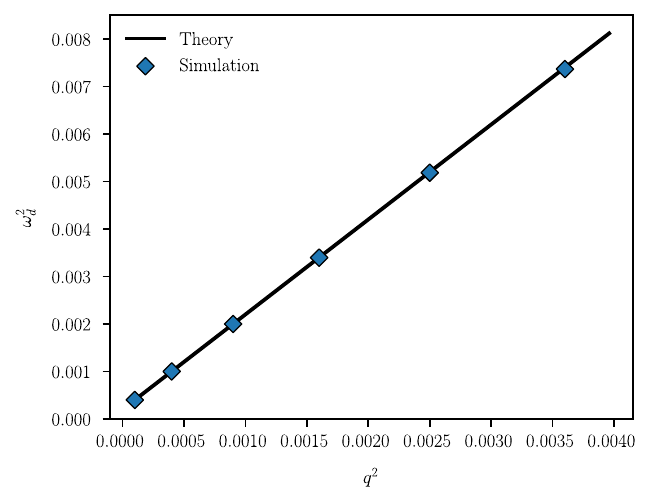}
    \caption{Squared damped frequency $\omega_d^2$ as a function of $q^2$. Simulation results (markers) are compared with the analytical prediction from the linearised dispersion relation.}
    \label{fig:omega2_vs_q2}
\end{figure}

\autoref{fig:omega2_vs_q2} presents the squared damped frequency $\omega_d^2$ as a function of $q^2$. A clear linear relationship is observed, in agreement with the dispersion relation prediction $\omega_d^2 = k^2 c_s^2 + 2q^2 - (\gamma/2)^2$. The simulation data closely follows this scaling, with the fitted slope consistent with the theoretical coefficient of 2 associated with the electrostatic contribution. This confirms that the Poisson-mediated coupling correctly reproduces both the qualitative dependence of the oscillation dynamics and also the quantitative strength of the electrostatic restoring term.

\subsection{Validation of the quasi-static magnetic Poisson-LBM coupling}

To validate the magnetic component of the coupled Poisson-LBM formulation, an analogous linear perturbation analysis is performed in which the electric forcing is excluded and the dynamics are driven solely by the magnetic coupling. This isolates the contribution of the quasi-static $B_z$ field, obtained from the Poisson solver, to the two-species LBM system.

Under the same small-amplitude perturbation about a homogeneous, charge-neutral base state, the magnetic interaction enters through the current-driven field and its associated Lorentz force. The resulting dynamics retain the same linear structure as in the quasi-static electric case, but with a modified restoring term reflecting the magnetic back-reaction on the flow. Following the same linearisation and Fourier reduction, the system again reduces to a damped harmonic oscillator for the charge density perturbation, with the same damping structure as in the quasi-static electric case. The key difference arises in the restoring term, which now takes the form
\begin{equation}
    \omega_0^2 = k^2 c_s^2 - 2q^2 U_0^2,
\end{equation}
reflecting the influence of the current-driven magnetic field and its feedback through the Lorentz force. This contrasts with the quasi-static electric case, where the coupling contributes a positive term to $\omega_0^2$, whereas here the magnetic interaction reduces the effective restoring strength.

The initial conditions consist of a small-amplitude antisymmetric sinusoidal perturbation imposed in the $y$-direction,
\begin{equation}
\rho_p = 1 + 0.001 \sin\!\left(k y\right), \qquad
\rho_m = 1 - 0.001 \sin\!\left(k y\right),
\end{equation}
together with a uniform background drift velocity in the $x$-direction,
\begin{equation}
u_{p,x} = u_{m,x} = U_0, \qquad u_{p,y} = u_{m,y} = 0,
\end{equation}
where $k=2\pi/N_Y$ is the wavenumber of a single-mode perturbation across the domain. The simulation is performed on a $256^2$ periodic lattice. This configuration generates a transverse current through the combined effect of the density perturbation and imposed drift, which drives the magnetic field evolution through the Poisson solver. A detailed derivation of the modified dispersion relation, together with the assumptions underlying the linearisation procedure and the role of the imposed small-amplitude scaling in maintaining consistency of the magnetic coupling, is provided in \ref{sec:bz_LB_derivation}. This derivation underpins the reduced oscillator form used throughout this validation.

The validation is performed using two complementary parameter sweeps. In the first case, the background drift velocity is fixed at $U_0 = 0.06$, while the effective charge magnitude is varied over the set $q = 0.01, 0.03, 0.06, 0.1$. In the second case, the charge is fixed at $q = 0.1$, and the drift velocity is varied over $U_0 = 0.01, 0.02, 0.04, 0.06$. To ensure a weakly damped regime across both sweeps, the damping ratio is controlled via
\begin{equation}
\frac{\gamma}{2\omega_0} < 0.03,
\end{equation}
with $\gamma = 2\nu_{pm} + \nu k^2$, where $\nu_{pm} = 4 \times 10^{-4}$ is the interspecies collision frequency and $\nu = 0.01$ is the kinematic viscosity. For the present domain with $N_X = N_Y = 256$, the wavenumber is $k = 2\pi/N_Y \approx 2.45 \times 10^{-2}$, giving $\gamma \approx 8.1 \times 10^{-4}$, with the viscous contribution $\nu k^2$ being negligible compared to the interspecies term. This condition is verified at the most restrictive parameter combinations across both sweeps. For the charge sweep, the lowest restoring frequency occurs at $q = 0.01$ with $U_0 = 0.06$, giving $\omega_0 \approx 1.41 \times 10^{-2}$ and hence $\gamma/(2\omega_0) \approx 2.85 \times 10^{-2}$. For the velocity sweep, the lowest case corresponds to $U_0 = 0.01$ with $q = 0.1$, yielding $\omega_0 \approx 1.41 \times 10^{-2}$ and hence $\gamma/(2\omega_0) \approx 2.86 \times 10^{-2}$. In both cases, $\gamma/(2\omega_0) < 0.03$, confirming that the system remains within the weakly damped regime across all parameter sweeps, with both sweeps lying close to the upper bound of the imposed criterion.

\begin{figure}[h]
    \centering

    \begin{subfigure}{0.49\textwidth}
        \centering
        \includegraphics[width=\textwidth]{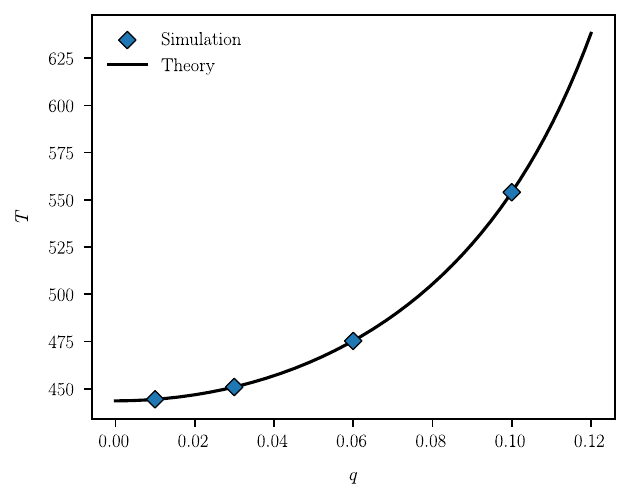}
        \caption{$T$ vs $q$ (fixed $U_0 = 0.06$).}
    \end{subfigure}
    \hfill
    \begin{subfigure}{0.49\textwidth}
        \centering
        \includegraphics[width=\textwidth]{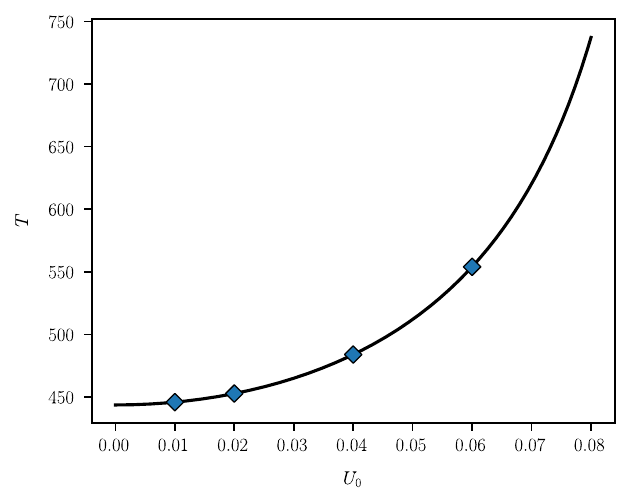}
        \caption{$T$ vs $U_0$ (fixed $q = 0.1$).}
    \end{subfigure}

    \caption{Oscillation period extracted from the density difference signal under variation of (left) charge magnitude and (right) drift velocity.}
    \label{fig:bz_period_sweep}
\end{figure}

\autoref{fig:bz_period_sweep} shows the comparison between the simulation-extracted oscillation period and the theoretical prediction across both parameter sweeps. A strong quantitative agreement is observed throughout the entire range of parameters considered. Across both the charge and velocity sweeps, the relative error between simulation and theoretical prediction remains below $10^{-3}$, with most cases lying well below this bound. No systematic trend in the deviation is observed across parameter space, and the agreement remains consistently strong from low to high values of both $q$ and $U_0$. These results confirm that the oscillation period extracted from the LBM dynamics is in excellent agreement with the theoretical prediction derived from the linearised magnetic coupling model, validating the correctness of the damped oscillator reduction across both parameter variations.

\begin{figure}[h]
    \centering

    \begin{subfigure}{0.49\textwidth}
        \centering
        \includegraphics[width=\textwidth]{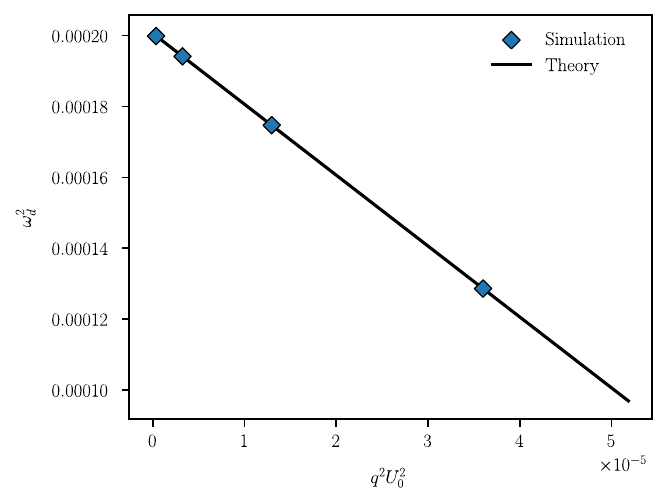}
        \caption{$\omega_d^2$ vs $q^2$ (fixed $U_0 = 0.06$).}
    \end{subfigure}
    \hfill
    \begin{subfigure}{0.49\textwidth}
        \centering
        \includegraphics[width=\textwidth]{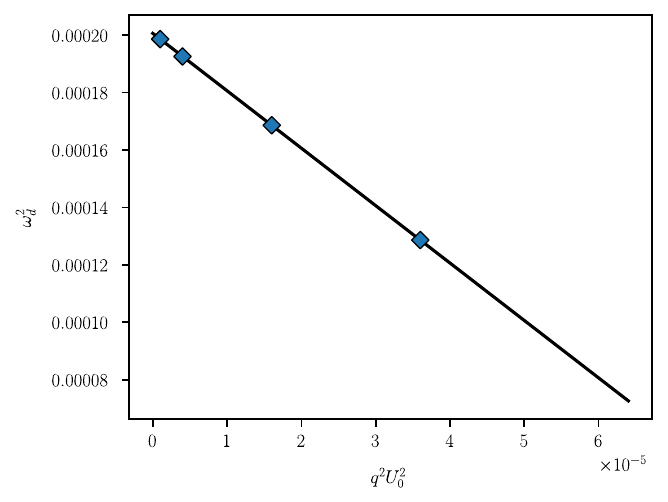}
        \caption{$\omega_d^2$ vs $U_0^2$ (fixed $q = 0.1$).}
    \end{subfigure}

    \caption{Comparison of the extracted damped frequency term with the theoretical prediction from the linearised dispersion relation under variation of magnetic coupling parameters.}
    \label{fig:bz_dispersion_sweep}
\end{figure}

\autoref{fig:bz_dispersion_sweep} compares the extracted damped frequency $\omega_d^2$ from the simulation with the theoretical prediction obtained from the linearised magnetic coupling dispersion relation. In both parameter sweeps, the numerical results collapse onto the predicted straight-line dependence when plotted against $q^2$ and $U_0^2$, respectively. This confirms that the restoring dynamics exhibit the expected linear scaling with respect to both the effective charge magnitude and the drift velocity squared. The agreement holds across the full range of parameters considered, with no observable deviation from linearity within numerical resolution. This demonstrates that the magnetic Poisson-LBM coupling correctly reproduces the predicted dispersion structure, and that the quadratic dependence on $q$ and $U_0$ is faithfully captured in the lattice formulation.

The upper bounds of the parameter sweeps are chosen to remain within a regime where the oscillatory response is clearly identifiable and consistent with the underlying linearised model. At higher values of $q$ and $U_0$, deviations from this regime are observed, although the precise mechanism responsible for the breakdown has not been explicitly isolated in this study. Both resolution-related effects, such as potential loss of Debye length resolution, and dynamical effects associated with the reduction of the effective restoring frequency through the $-2q^2 U_0^2$ term, may contribute to this behaviour. A systematic separation of these effects is beyond the scope of the present validation and is not required for the conclusions drawn here. Within the parameter range considered, the system consistently exhibits agreement with the theoretical predictions for both the oscillation period and the dispersion relation, confirming the validity of the reduced damped oscillator description of the magnetic Poisson-LBM coupling.

It is important to emphasise that the quasi-static electric and magnetic Poisson solvers enter the model in an additive manner through their respective forcing contributions. As such, validating each component independently does not imply a decoupling of the full system, but rather confirms that each contribution is correctly represented within the numerical framework. Their combined effect in the full model is therefore expected to follow by linear superposition of the individually validated mechanisms. The separation of the two cases in this study was performed solely to isolate their individual contributions to the dynamics and to enable controlled initialisation tailored to each physical regime. The full coupled Poisson-LBM system is therefore validated at the component level and is expected to reproduce the correct combined behaviour when both fields are active simultaneously.

\subsection{Resolution-dependent stability and Debye-length effects in the coupled system}

Within the fully coupled multi-species lattice Boltzmann-Poisson formulation, a transition in the temporal evolution of the charge density perturbation is observed as the charge coupling parameter $q$ is increased, corresponding to a progressive reduction in the electrostatic screening length. The present study considers the same initial conditions and parameter set as the quasi-static electric validation case of the lattice Boltzmann-Poisson system, with both quasi-static electric and magnetic Poisson solvers active. The damping parameters associated with interspecies momentum exchange and viscosity are held constant, and the system response is examined solely as a function of $q$.

For small values of $q$, the perturbation decays over time, consistent with relaxation toward equilibrium. Beyond a critical range of coupling strength, however, the same perturbation exhibits sustained growth and eventual violation of the LBM stability criterion. This behaviour occurs without any modification to the collision operator or forcing structure, which remain unchanged across all cases. To characterise this transition, the electrostatic screening length is considered in relation to the lattice resolution. The Debye length is given by
\begin{equation}
\lambda_D = \sqrt{\frac{\epsilon k_B T}{n_0 q^2}}.
\end{equation}
Within the isothermal lattice Boltzmann framework, the pressure satisfies
\begin{equation}
p = n k_B T = n m c_s^2.
\end{equation}
Equating the two expressions yields
\begin{equation}
k_B T = m c_s^2.
\end{equation}
Substituting into the Debye length expression gives
\begin{equation}
\lambda_D = \sqrt{\frac{\epsilon m c_s^2}{n_0 q^2}}.
\end{equation}
In the present formulation, the number density is identified with the mass density under the standard lattice Boltzmann scaling, such that $\rho \equiv n$, consistent with the isothermal closure employed in the fluid model. The reference density $n_0$ is accordingly expressed in terms of the corresponding reference mass density $\rho_0$.

\begin{figure}[h]
    \centering
    \includegraphics[width=0.9\linewidth]{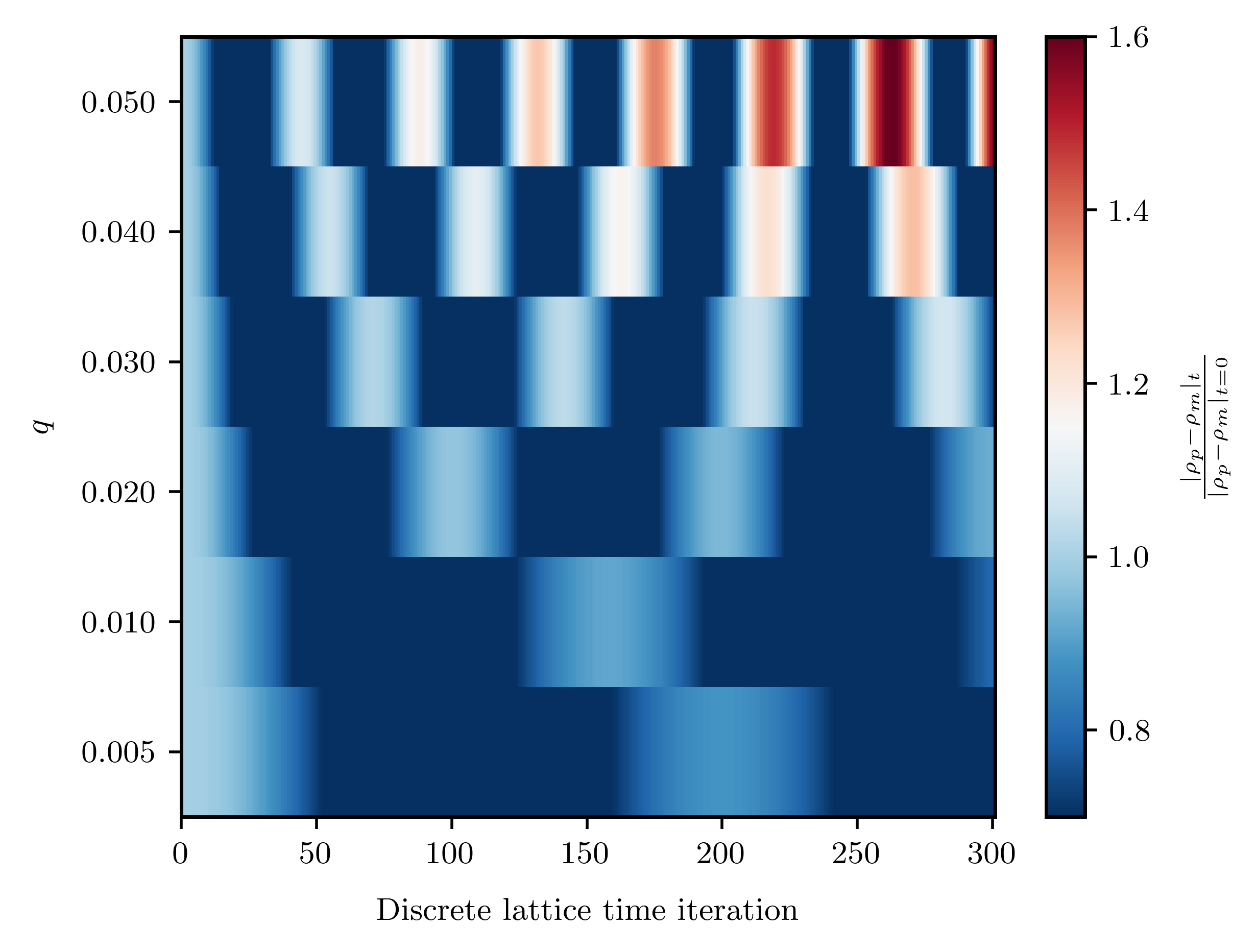}
    \caption{Normalised amplitude evolution of the charge density perturbation, $\frac{|\rho_p - \rho_m|}{|\rho_p - \rho_m|_{t=0}}$, as a function of time and charge coupling parameter $q$.}
    \label{fig:stability_heatmap}
\end{figure}

As detailed in the model formulation, the electromagnetic equations are written in non-dimensional form, in which the permittivity (and permeability) are absorbed into the scaling of the variables and set to unity without loss of generality. Similarly, the reference density is inherited from the quasi-static electric lattice Boltzmann validation configuration used as the baseline for the present study, for which the uniform background density is $\rho_0 = 1$ in lattice units. The particle mass is likewise taken as $m = 1$, consistent with the chosen normalisation. Under this scaling, the screening length reduces to
\begin{equation}
\lambda_D = \frac{c_s}{q}.
\end{equation}
In lattice units, $\Delta x = 1$, and a dimensionless screening parameter is defined relative to the effective computational domain resolution as
\begin{equation}
\Pi_D = \frac{\lambda_D}{N_X \Delta x} = \frac{c_s}{q N_X}.
\end{equation}
This parameter provides a measure of the relative scale of electrostatic screening with respect to the effective lattice resolution of the computational domain. In the following, the stability behaviour of the coupled system is examined as a function of this screening parameter $\Pi$, through the heat map of perturbation evolution (\autoref{fig:stability_heatmap}). It clearly shows a transition in the temporal evolution of the antisymmetric density perturbation as the screening parameter is reduced (equivalently, as $q$ increases). Over the range of cases considered, the corresponding values of $\Pi_D$ decrease from approximately $4.5\times10^{-1}$ ($q=0.005$) to $4.5\times10^{-2}$ ($q=0.05$). For $q \leq 0.02$, corresponding to larger values of $\Pi_D$, the perturbations decay monotonically in time, consistent with relaxation towards equilibrium. In contrast, for $q \geq 0.03$, a distinct departure from this behaviour is observed, where the normalised perturbation amplitude increases over time instead of decaying. This change is most pronounced at $q=0.05$, where the amplitude reaches approximately $1.6$ times its initial value within the simulated time window. The figure also indicates a systematic increase in the temporal frequency of the perturbation with increasing $q$, corresponding to a reduction in the characteristic oscillation period. This reflects increasingly rapid charge separation dynamics as the coupling strength is increased. All cases lie within the underdamped regime of the corresponding linearised two-species dynamics, in the sense that $\omega_0^2 > 0$ and $\omega_0 > \gamma/2$. Within this regime, the continuum model does not support growth of perturbation amplitudes in the absence of external forcing. The observed amplification is therefore not attributable to the underlying oscillator dynamics, and is instead consistent with numerical effects arising from insufficient resolution of the electrostatic screening scale at larger values of $q$.

\begin{figure}[h]
    \centering
    \includegraphics[width=0.9\linewidth]{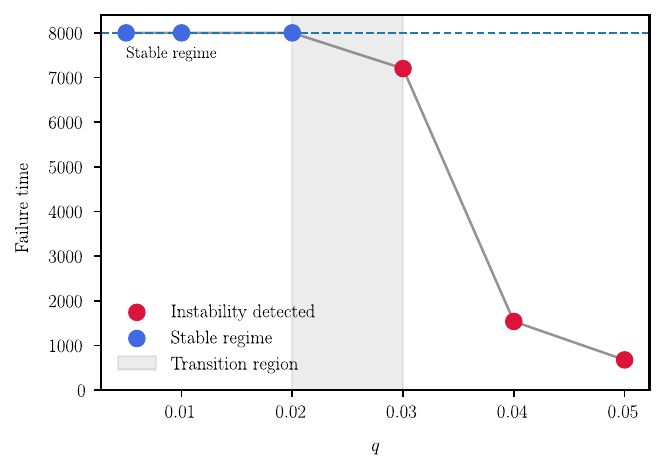}
    \caption{Failure time (in terms of discrete lattice time steps) of the LBM stability criterion, defined by $\max\|\mathbf{u}_s\| > 0.1$, as a function of charge coupling parameter $q$.}
    \label{fig:failure_time_vs_q}
\end{figure}

This behaviour is further quantified in \autoref{fig:failure_time_vs_q}, where the time at which the simulation violates the LBM stability criterion, defined by $\max |u_{s, \delta}| > 0.1$, is shown as a function of the coupling parameter $q$. Consistent with the trends observed in the heat map, no instability is detected within the simulated time window for $q \leq 0.02$, corresponding to the regime in which perturbations decay. In these cases, the amplitude continues to decrease and the simulations remain stable beyond the time horizon shown, such that the reported value represents a visualisation cap rather than a failure time. In contrast, for $q \geq 0.03$, a finite failure time is observed, which decreases rapidly with increasing $q$. This reflects the accelerated growth of the antisymmetric mode at larger coupling strengths, leading to earlier breakdown of the numerical solution. The failure-time behaviour therefore provides a quantitative measure of the same transition identified in \autoref{fig:stability_heatmap}, linking the onset of perturbation growth to the eventual violation of the stability limits of the lattice Boltzmann scheme.

It is important to emphasise that the values of the screening parameter $\Pi_D$ identified here do not represent universal thresholds for instability. The transition observed in this study is specific to the present configuration and depends on numerical factors such as domain resolution, with the corresponding values of $q$ at which instability arises shifting under grid refinement. The results should therefore be interpreted as indicative of a resolution-dependent transition, rather than a sharply defined stability boundary. Furthermore, while increasing the effective damping in the system can delay the onset of instability or suppress the growth of perturbations over finite time intervals, this does not alter the underlying expectation from the continuum model. In the absence of external forcing, the antisymmetric mode should decay for all parameter values considered. The observed growth at larger $q$ is therefore not a physical feature of the system, but a numerical artefact arising from insufficient resolution of the electrostatic screening scale. The purpose of this analysis is to demonstrate the existence of a resolution-driven constraint within the coupled formulation. This constraint must be accounted for when selecting simulation parameters, particularly as increasing $q$ reduces the electrostatic screening length, leading to progressively finer spatial scales that must be resolved on the lattice.

\paragraph*{Influence of collision operator on stability threshold}
To assess whether the choice of collision operator affects the resolution-dependent stability boundary identified above, the critical charge coupling parameter $q_{\mathrm{crit}}$ is compared between the central moments (CM) operator used throughout this work and a standard Bhatnagar--Gross--Krook (BGK) collision operator \cite{LBM_Principles} with Guo forcing \cite{Guo_forcing}. Both operators are tested over a range of relaxation times $\tau_\nu$ and grid resolutions, while all other parameters are held fixed. The resulting critical thresholds for the onset of amplitude growth are summarised in \autoref{tab:cm_vs_bgk_all}.

\begin{table*}[h]
    \centering
    \caption{Critical charge coupling parameter $q_{\mathrm{crit}}$ for the onset of amplitude growth, comparing BGK and central moments (CM) collision operators at varying $\tau_\nu$ and grid resolutions.}
    \label{tab:cm_vs_bgk_all}
    \begin{tabular}{|c|cc|cc|cc|}
        \hline
        & \multicolumn{2}{c|}{$64 \times 64$}
        & \multicolumn{2}{c|}{$128 \times 128$}
        & \multicolumn{2}{c|}{$256 \times 256$} \\
        \hline
        $\tau_\nu$
        & BGK & CM
        & BGK & CM
        & BGK & CM \\
        \hline
        0.501 & 0.024 & 0.037 & 0.024 & 0.028 & 0.024 & 0.025 \\
        0.53  & 0.026 & 0.037 & 0.024 & 0.028 & 0.024 & 0.025 \\
        0.55  & 0.027 & 0.038 & 0.024 & 0.028 & 0.024 & 0.025 \\
        0.60  & 0.030 & 0.039 & 0.025 & 0.028 & 0.024 & 0.025 \\
        0.70  & 0.035 & 0.041 & 0.027 & 0.029 & 0.025 & 0.025 \\
        1.00  & 0.046 & 0.046 & 0.031 & 0.031 & 0.026 & 0.026 \\
        \hline
    \end{tabular}
\end{table*}

At coarse resolution, the CM operator consistently sustains larger critical values of $q_{\mathrm{crit}}$ than BGK at low relaxation times. On the $64 \times 64$ grid, the CM formulation provides an approximately $40\%$ larger stability margin near $\tau_\nu = 0.53$, indicating a substantially delayed onset of instability. This behaviour is attributable to the explicit regularisation of non-hydrodynamic moments in the CM formulation, which damps spurious short-wavelength modes that remain insufficiently controlled in the BGK scheme as $\tau_\nu \rightarrow 0.5$. The enhancement, however, does not continue indefinitely as $\tau_\nu$ decreases: for the coarsest grid, the CM threshold saturates near $q_{\mathrm{crit}} \approx 0.037$ for $\tau_\nu \lesssim 0.53$, suggesting that the regularisation benefit reaches a limiting value once the dominant unresolved modes have been suppressed. As $\tau_\nu$ increases, the difference between the two collision operators progressively diminishes. At $\tau_\nu = 1.0$, both formulations produce identical critical thresholds for all resolutions considered. This equivalence is expected because the relaxation rate becomes $\omega = 1/\tau_\nu = 1$, reducing the CM relaxation matrix to the identity and rendering the collision step algebraically equivalent to BGK. 

Grid refinement substantially reduces the discrepancy between the two formulations. On the $128 \times 128$ grid, the separation between BGK and CM thresholds is already significantly smaller than on the coarsest mesh. By $256 \times 256$, the critical values differ by at most $0.001$ across the entire range of $\tau_\nu$ considered. This convergence indicates that the additional damping introduced by the CM operator primarily acts on poorly resolved scales, whose influence weakens as the electrostatic screening length becomes increasingly resolved by the computational mesh. Our results confirm that the instability mechanism is fundamentally governed by insufficient spatial resolution of the electrostatic screening length rather than by the specific form of the collision operator. Nevertheless, the collision model exerts a non-negligible influence on the precise stability boundary, particularly at low relaxation times where the CM formulation appreciably enlarges the stable parameter range through enhanced damping of non-hydrodynamic modes.

\section{Conclusion}    \label{sec:conclusion}

This work has presented a multispecies fluid framework for pair-ion and other plasma-like systems, comprising species of comparable mass, together with a drag-based interspecies coupling formulation and a set of analytical validation benchmarks. The framework has been implemented in two dimensions using a central-moments-based lattice Boltzmann method, though both the drag formulation and the electromagnetic coupling are defined at the macroscopic level and are applicable to any Navier-Stokes-based multispecies solver.

The drag-based coupling was shown to conserve species mass and total momentum to machine precision, and to recover the barycentric velocity equilibrium formulation as a limiting case. This recovery was established analytically: the drag and barycentric formulations perform the identical momentum update at a coupling strength of $\nu_{pm} = 0.5$, and depart only at second order in the slip amplitude, where the drag formulation additionally represents the work done by the friction force. Two distinct relaxation regimes were identified analytically and confirmed numerically: monotonic decay at low collision frequencies and damped oscillatory decay at high collision frequencies, with special rapid-relaxation cases explained through the discretisation of the forcing scheme. Under spatially varying initial conditions, the relaxation separated cleanly into a coupling-dominated stage followed by a transport-dominated stage independent of the collision frequency. When balanced against an externally imposed electric field, the drag formulation achieved steady-state slip velocities in agreement with analytical predictions and sustained approximately twice the forcing amplitude tolerated by the BVE approach. Recovery of single-fluid Navier-Stokes behaviour under strong coupling was confirmed against reference lid-driven cavity solutions.

The quasi-static electromagnetic extension was validated against analytical benchmarks derived by linearising the coupled system and reducing it to a damped harmonic oscillator for the charge density perturbation. For both the quasi-static electric and magnetic coupling paths, the predicted decay rates and oscillation frequencies were confirmed numerically. With the full coupled solver active, increasing the charge coupling parameter was found to induce a transition from stable damped behaviour to numerical instability, identified as a resolution-dependent artefact associated with under-resolution of the electrostatic screening length rather than a physical instability of the continuum system. 

The framework has been demonstrated for two species of comparable mass but extends to arbitrary species counts through pairwise drag interactions. The quasi-static approximation restricts applicability to regimes in which electromagnetic wave propagation is not significant, but eliminates the timescale mismatch that arises when coupling fluid solvers to full Maxwell dynamics. Possible extensions include application to physically relevant geometries, comparison with magnetohydrodynamic formulations for conducting fluids, incorporation of energy equations, and generalisation to three dimensions. The analytical benchmarks derived here may also serve as standard verification problems for other multispecies solvers adopting a similar coupling architecture.

\section*{Acknowledgements}

S.P. is grateful to Shashank Venkateswaran for helpful discussions and for verifying the mathematical derivations used in the benchmark cases.

\section*{Supplemental material}
The codes used to generate the results presented in this study are freely available at \url{https://github.com/SIG-LBM-Multiphysics-Modelling/Multispecies_EM_LBM}.

\appendix

\section{Derivation of the quasi-static magnetic field Poisson equation} \label{sec:magnetic_poisson_derivation}

We begin from Ampère’s law in its full form,
\begin{equation}
\boldsymbol{\nabla} \times \mathbf{B} = \mu_0 \mathbf{J} + \mu_0 \epsilon_0 \partial_t \mathbf{E}.
\end{equation}

Under the quasi-static approximation adopted in this work, the displacement current is neglected due to the assumed separation of time scales between fluid and electromagnetic dynamics. In addition, the magnetic permeability is absorbed into the non-dimensional scaling of the system, and is taken as $\mu_0 = 1$, consistent with the non-dimensional formulation introduced in the methodology section. The governing equation therefore reduces to
\begin{equation}
\boldsymbol{\nabla} \times \mathbf{B} = \mathbf{J}.
\end{equation}

Taking the curl of both sides yields
\begin{equation}
\boldsymbol{\nabla} \times (\boldsymbol{\nabla} \times \mathbf{B}) = \boldsymbol{\nabla} \times \mathbf{J}.
\end{equation}

Using the vector identity
\begin{equation}
\boldsymbol{\nabla} \times (\boldsymbol{\nabla} \times \mathbf{B}) = \boldsymbol{\nabla} (\boldsymbol{\nabla} \cdot \mathbf{B}) - \nabla^2 \mathbf{B},
\end{equation}

and using Gauss’s law for magnetism, $\boldsymbol{\nabla} \cdot \mathbf{B} = 0$, this reduces to
\begin{equation}
-\nabla^2 \mathbf{B} = \boldsymbol{\nabla} \times \mathbf{J}.
\end{equation}

Rearranging gives the Poisson form for the magnetic field,
\begin{equation}
\nabla^2 \mathbf{B} = - \boldsymbol{\nabla} \times \mathbf{J}.
\end{equation}

For the two-dimensional configuration considered in this work, the magnetic field is assumed to have only an out-of-plane component, $\mathbf{B} = B_z \hat{\mathbf{k}}$. The governing equation therefore reduces to
\begin{equation}
\nabla^2 B_z = - (\boldsymbol{\nabla} \times \mathbf{J})_z,
\end{equation}
where the curl term in Cartesian coordinates is given by
\begin{equation}
(\boldsymbol{\nabla} \times \mathbf{J})_z = \partial_x J_y - \partial_y J_x.
\end{equation}

\section{Linearised quasi-static electric coupling: derivation of the validation benchmark} \label{sec:phi_LB_derivation}

\subsection{Initialisation and perturbation form}

To analyse the coupled dynamics, we consider a small-amplitude perturbation about a homogeneous, charge-neutral base state. Two species are considered: the positively charged species, denoted by the subscript $p$, and the negatively charged species, denoted by the subscript $m$, where $s \in \{p,m\}$.

In the numerical implementation, the initial condition is prescribed as a sinusoidal density perturbation of the form
\begin{equation}
\rho_p = 1.0 + A \sin\left(\frac{2\pi x}{N_X}\right), \qquad
\rho_m = 1.0 - A \sin\left(\frac{2\pi x}{N_X}\right), \qquad
\mathbf{u}_p = \mathbf{u}_m = \mathbf{0},
\end{equation}
where $x=i$ denotes the lattice coordinate and $k=2\pi/N_X$ is the wavenumber of the imposed perturbation. For the purpose of analysis, this is interpreted as a small-amplitude perturbation about a homogeneous, charge-neutral equilibrium state. Two species are considered: the positively charged species, denoted by the subscript $p$, and the negatively charged species, denoted by $m$, where $s \in \{p,m\}$.

The equilibrium state is defined by
\begin{equation}
\rho_p = \rho_m = \rho_0, \qquad \mathbf{u}_p = \mathbf{u}_m = \mathbf{0}.
\end{equation}

Departures from equilibrium are assumed to be small, and all subsequent analysis retains only first-order contributions in these perturbations.

\subsection{Governing equations and linearisation}

We analyse a two-species isothermal fluid consisting of positively and negatively charged components, denoted by $p$ and $m$ respectively, evolving on a periodic domain. The dynamics are governed by macroscopic lattice Boltzmann-consistent equations with coupling through quasi-static electric forcing and symmetric interspecies momentum exchange.

The macroscopic equations for each species are
\begin{gather}
    \partial_t \rho_s + \boldsymbol{\nabla} \cdot (\rho_s \mathbf{u}_s) = 0,\\
    \rho_s \left( \partial_t \mathbf{u}_s + \mathbf{u}_s \cdot \boldsymbol{\nabla} \mathbf{u}_s \right)
    = -c_s^2 \boldsymbol{\nabla} \rho_s + \mathbf{F}_s + \rho_s \nu \nabla^2 \mathbf{u}_s.
\end{gather}

We introduce the charge density and relative velocity variables
\begin{equation}
\rho_q = q(\rho_p - \rho_m), \qquad \mathbf{u}_{\mathrm{rel}} = \mathbf{u}_p - \mathbf{u}_m.
\end{equation}

Subtracting the $m$-equation from the $p$-equation for both continuity and momentum yields the difference system. For the continuity equation, multiplying by the effective charge of each species $q$, gives
\begin{equation} \label{eq:charge_continuity}
\partial_t \rho_q + q \rho_0 \boldsymbol{\nabla} \cdot \mathbf{u}_{\mathrm{rel}} = 0.
\end{equation}

Under the assumption of small perturbations, quadratic terms such as the difference between
$\mathbf{u}_s \cdot \boldsymbol{\nabla} \mathbf{u}_s$ terms are neglected. The momentum equation therefore reduces to
\begin{equation} \label{eq:momentum_diff_continuity}
    \rho_0 \partial_t \mathbf{u}_{\mathrm{rel}} = -\frac{c_s^2}{q} \boldsymbol{\nabla} \rho_q + (\mathbf{F}_p - \mathbf{F}_m) + \rho_0 \nu \nabla^2 \mathbf{u}_{\mathrm{rel}}.
\end{equation}

The forcing difference $(\mathbf{F}_p - \mathbf{F}_m)$ consists of an electrostatic contribution and an interspecies drag contribution. For the electrostatic force, using $\mathbf{F}_p^{(E)} = q\mathbf{E}$ and $\mathbf{F}_m^{(E)} = -q\mathbf{E}$, the difference is
\begin{equation}
    \mathbf{F}_p^{(E)} - \mathbf{F}_m^{(E)} = 2q\mathbf{E}.
\end{equation}

For the interspecies drag, linearisation about $\rho_p = \rho_m = \rho_0$ gives $\mu_r \approx \rho_0$, so that
\begin{equation}
    \mathbf{F}_p^{(D)} = \rho_0 \nu_{pm} (\mathbf{u}_m - \mathbf{u}_p), \qquad
    \mathbf{F}_m^{(D)} = \rho_0 \nu_{pm} (\mathbf{u}_p - \mathbf{u}_m),
\end{equation}
which yields
\begin{equation}
    \mathbf{F}_p^{(D)} - \mathbf{F}_m^{(D)} = -2\rho_0 \nu_{pm} \mathbf{u}_{\mathrm{rel}}.
\end{equation}

Combining both contributions,
\begin{equation}
    \mathbf{F}_p - \mathbf{F}_m = 2q\mathbf{E} - 2\rho_0 \nu_{pm} \mathbf{u}_{\mathrm{rel}}.
\end{equation}

The electric field is determined self-consistently through the Poisson equation, where the charge density satisfies
\begin{equation}
    \nabla^2 \phi = -\rho_q, \qquad \mathbf{E} = -\boldsymbol{\nabla} \phi.
\end{equation}

Substituting the definition of the electric field into the forcing difference yields
\begin{equation}
    \mathbf{F}_p - \mathbf{F}_m = -2q \boldsymbol{\nabla} \phi - 2\rho_0 \nu_{pm} \mathbf{u}_{\mathrm{rel}}.
\end{equation}

\subsection{Fourier representation}

We consider perturbations in a periodic domain of length $L$. In such a domain, it is natural to represent spatially varying fields as Fourier modes, since any periodic function can be decomposed into a sum of sinusoidal components. We therefore write
\begin{equation}
    h(x,t) = \hat{h}(t)e^{ikx},
\end{equation}
where $k = 2\pi n / L$ is the wavenumber associated with mode $n$. The integer $n$ labels the number of complete spatial oscillations that fit within the domain, and therefore selects a specific wavelength $\lambda = L/n$. Here, $h$ denotes a generic field variable, as all macroscopic quantities appearing in the governing equations may be decomposed into this form. In the present setup, the initial condition is a single sinusoidal perturbation, so only one Fourier mode (the chosen $n$ corresponding to the imposed wavelength) is present. The quantity $\hat{h}(t)$ represents the time-dependent amplitude and phase of that Fourier mode.

Under this representation, spatial derivatives reduce to algebraic multipliers,
\begin{equation}
    \partial_x \rightarrow ik, \qquad \partial_x^2 \rightarrow -k^2.
\end{equation}

A sinusoidal initial perturbation of the form $\sin(kx)$ is represented using the complex exponential $e^{ikx}$, with the physical solution recovered by taking the real part. The perturbation is taken to vary only in the $x$-direction, so only the corresponding velocity component is retained. The complex representation is used for algebraic convenience.

In the discrete lattice used in the simulations, the domain length is $L = N_X \Delta x$, and with $\Delta x = 1$ in lattice units this reduces to $L = N_X$. The wavenumber is therefore given by $k = 2\pi n / N_X$. Spatial operators acting on Fourier modes can be obtained directly by applying the corresponding finite-difference stencils to a plane wave $e^{ikx_i}$, where $x_i = i\Delta x$.

For the first-order gradient associated with the streaming-induced macroscopic derivative, the central difference form is
\begin{equation}
    \partial_x h \;\sim\; \frac{h_{i+1} - h_{i-1}}{2\Delta x}.
\end{equation}

Applying this operator to a Fourier mode $h_i = e^{ikx_i}$ gives
\begin{equation}
    \frac{e^{ik(x_i+\Delta x)} - e^{ik(x_i-\Delta x)}}{2\Delta x} = e^{ikx_i} \frac{e^{ik\Delta x} - e^{-ik\Delta x}}{2\Delta x} = i\,e^{ikx_i}\,\frac{\sin(k\Delta x)}{\Delta x}.
\end{equation}

Thus, the Fourier mode is preserved and the operator acts as a multiplicative eigenvalue $i\tilde{k}$, with
\begin{equation}
    \tilde{k} = \frac{\sin(k\Delta x)}{\Delta x}.
\end{equation}
In lattice units ($\Delta x = 1$), this reduces to $\tilde{k} = \sin(k)$.

Similarly, the Laplacian appearing in the Poisson solver is replaced by its standard discrete counterpart. Acting on Fourier modes, this operator yields an exact lattice eigenvalue which differs from the continuum limit $-k^2$ at finite resolution. In lattice units, this discrete representation is given by
\begin{equation}
    \tilde{k}_L^2 = 4\sin^2\left(\frac{k}{2}\right),
\end{equation}
such that the Laplacian acts as $-\tilde{k}_L^2$ on a Fourier mode $e^{ikx}$.

However, the present study focuses on long-wavelength perturbations on a sufficiently refined grid, such that $k \ll 1$ in lattice units. In this regime, the discrete spectral responses of the lattice operators approach their leading-order continuum forms, with $\sin(k) \approx k$ and $4\sin^2(k/2) \approx k^2$, and higher-order lattice corrections become negligible at the level of accuracy required for the present validation.

It is important to note that this approximation is used only within the analytical dispersion model derived for comparison with the simulation. The numerical scheme itself is not modified and continues to evolve the distribution functions using the full lattice Boltzmann dynamics, together with the discrete Poisson operator for the electrostatic potential.

As a result, the continuum wavenumber $k = 2\pi n / N_X$ is retained in the analytical derivation for clarity, while the simulation operates on the corresponding discrete lattice representation throughout.

We therefore write the perturbations as
\begin{equation}
    \rho_q(x,t) = \hat{\rho}_q(t)e^{ikx}, \qquad
    u_{\mathrm{rel}}(x,t) = \hat{u}_{\mathrm{rel}}(t)e^{ikx},
\end{equation}
and substitute this ansatz into the linearised macroscopic equations.

Using $\partial_x \rightarrow ik$, the charge continuity equation becomes
\begin{equation} \label{eq:fourier_charge_continuity}
    \partial_t \hat{\rho}_q = -q\rho_0 (ik)\hat{u}_{\mathrm{rel}}.
\end{equation}

Here the common spatial factor $e^{ikx}$ has been factored out from all terms. Since the governing equations are linear with constant coefficients in space, Fourier modes decouple and each mode evolves independently, allowing the system to be written directly in terms of the Fourier amplitudes.

For the relative momentum equation, taking the difference of the two species momentum equations and applying the same Fourier substitution gives
\begin{equation} \label{eq:fourier_momentum}
    \partial_t \hat{u}_{\mathrm{rel}} = -\frac{c_s^2}{q\rho_0}(ik)\hat{\rho}_q + \frac{1}{\rho_0}(\hat{F}_p - \hat{F}_m) - \nu k^2 \hat{u}_{\mathrm{rel}}.
\end{equation}

Substituting the Fourier representation into the force difference, and using $\boldsymbol{\nabla} \rightarrow ik$, the electrostatic term becomes
\begin{equation}
    -2q \boldsymbol{\nabla} \phi \;\;\rightarrow\;\; -2q (ik)\hat{\phi}.
\end{equation}

From the Poisson equation,
\begin{equation}
    \nabla^2 \phi = -\rho_q \;\;\Rightarrow\;\; -k^2 \hat{\phi} = -\hat{\rho}_q \;\;\Rightarrow\;\; \hat{\phi} = \frac{\hat{\rho}_q}{k^2}.
\end{equation}

Therefore,
\begin{equation}
    -2q (ik)\hat{\phi} = -\frac{2q\,ik}{k^2}\hat{\rho}_q.
\end{equation}

The drag term transforms directly as
\begin{equation}
    -2\rho_0 \nu_{pm} \mathbf{u}_{\mathrm{rel}} \;\;\rightarrow\;\; -2\rho_0 \nu_{pm} \hat{u}_{\mathrm{rel}}.
\end{equation}

Thus, in Fourier space,
\begin{equation}
    \hat{F}_p - \hat{F}_m = -\frac{2q\,ik}{k^2}\hat{\rho}_q - 2\rho_0 \nu_{pm} \hat{u}_{\mathrm{rel}}.
\end{equation}

Substituting this into the relative momentum equation gives (keeping $\rho_0=1$)
\begin{equation}
    \partial_t \hat{u}_{\mathrm{rel}} = -\frac{c_s^2}{q\rho_0}(ik)\hat{\rho}_q -\frac{2q}{\rho_0}\frac{ik}{k^2}\hat{\rho}_q - \left(2\nu_{pm} + \nu k^2\right)\hat{u}_{\mathrm{rel}}.
\end{equation}

Rearranging,
\begin{equation}
    \partial_t \hat{u}_{\mathrm{rel}} = -\frac{ik}{q\rho_0}
    \left(c_s^2 + \frac{2q^2}{k^2} \right)\hat{\rho}_q - \left(2\nu_{pm} + \nu k^2\right)\hat{u}_{\mathrm{rel}}.
\end{equation}

We now eliminate $\hat{u}_{\mathrm{rel}}$ to obtain a closed equation for $\hat{\rho}_q$.

Differentiating the continuity equation with respect to time gives
\begin{equation}
    \partial_t^2 \hat{\rho}_q
    = -q\rho_0 (ik)\,\partial_t \hat{u}_{\mathrm{rel}}.
\end{equation}

Substituting the expression for $\partial_t \hat{u}_{\mathrm{rel}}$ yields
\begin{equation}
    \partial_t^2 \hat{\rho}_q = -q\rho_0 (ik)\left[-\frac{ik}{q\rho_0} \left( c_s^2 + \frac{2q^2}{k^2} \right)\hat{\rho}_q - \left(2\nu_{pm} + \nu k^2\right)\hat{u}_{\mathrm{rel}} \right].
\end{equation}

Expanding the first term,
\begin{equation}
    (-q\rho_0 ik)\left(-\frac{ik}{q\rho_0}\right)
    = (ik)^2 = -k^2,
\end{equation}
so that
\begin{equation}
    \partial_t^2 \hat{\rho}_q = -k^2 \left(c_s^2 + \frac{2q^2}{k^2} \right)\hat{\rho}_q + q\rho_0 (ik)\left(2\nu_{pm} + \nu k^2\right)\hat{u}_{\mathrm{rel}}.
\end{equation}

Using the continuity equation to eliminate $\hat{u}_{\mathrm{rel}}$,
\begin{equation}
    q\rho_0 (ik)\hat{u}_{\mathrm{rel}} = -\partial_t \hat{\rho}_q,
\end{equation}
we obtain
\begin{equation}
    \partial_t^2 \hat{\rho}_q = -k^2 \left(c_s^2 + \frac{2q^2}{k^2} \right)\hat{\rho}_q - \left(2\nu_{pm} + \nu k^2\right)\partial_t \hat{\rho}_q.
\end{equation}

Rearranging,
\begin{equation} \label{eq:fourier_oscillator_charge_equation}
    \partial_t^2 \hat{\rho}_q + \left(2\nu_{pm} + \nu k^2\right)\partial_t \hat{\rho}_q + k^2 \left(c_s^2 + \frac{2q^2}{k^2} \right)\hat{\rho}_q = 0.
\end{equation}

This equation has the form of a damped harmonic oscillator,
\begin{equation}
    \partial_t^2 \hat{\rho}_q + \gamma\,\partial_t \hat{\rho}_q + \omega_0^2\,\hat{\rho}_q = 0,
\end{equation}
with damping coefficient
\begin{equation}
    \gamma = 2\nu_{pm} + \nu k^2,
\end{equation}
and natural frequency
\begin{equation}
    \omega_0^2 = k^2 c_s^2 + 2q^2.
\end{equation}

The general solution is therefore
\begin{equation}
    \hat{\rho}_q(t) = A\,e^{-\gamma t/2} \cos\left(\omega_d t + \varphi\right),
\end{equation}
where the damped frequency is
\begin{equation}
    \omega_d = \sqrt{\omega_0^2 - \left(\frac{\gamma}{2}\right)^2}.
\end{equation}

For the present initial condition, $\hat{u}_{\mathrm{rel}}(0)=0$, the phase is $\varphi = 0$, corresponding to an initial maximum in $\hat{\rho}_q$.

\section{Linearised quasi-static magnetic coupling: derivation of the validation benchmark} \label{sec:bz_LB_derivation}

\subsection{Initialisation and perturbation form}

Following the framework established in \autoref{sec:phi_LB_derivation}, we consider a small-amplitude perturbation about a homogeneous, charge-neutral base state. Two species are considered: the positively charged species, denoted by the subscript $p$, and the negatively charged species, denoted by the subscript $m$, where $s \in \{p,m\}$.

In contrast to the quasi-static electric case, magnetic coupling arises through the current density and does not contribute at first order in the absence of a background flow. To obtain a non-trivial linear response, both species are therefore initialised with a uniform background velocity $U_0$ in the $x$-direction.

The initial condition is prescribed as a sinusoidal density perturbation in the $y$-direction:
\begin{equation}
    \rho_p = 1.0 + A \sin\left(\frac{2\pi y}{N_Y}\right), \qquad \rho_m = 1.0 - A \sin\left(\frac{2\pi y}{N_Y}\right),
\end{equation}
and
\begin{equation}
    \mathbf{u}_p = (U_0, 0), \qquad \mathbf{u}_m = (U_0, 0),
\end{equation}
where $y=j$ denotes the lattice coordinate and $k=2\pi/N_Y$ is the wavenumber of the imposed perturbation. The perturbation is introduced in the $y$-direction to ensure a non-zero curl of the current density, which is required to generate a magnetic field through the Poisson equation. A spatial variation of the charge density in $y$, combined with a current component in the $x$-direction, produces a non-zero $(\boldsymbol{\nabla} \times \mathbf{J})_z$, enabling the generation of $B_z$.

The charge density, relative velocity, and current density are defined as
\begin{equation}
    \rho_q = q(\rho_p - \rho_m), \qquad
    \mathbf{u}_{\mathrm{rel}} = \mathbf{u}_p - \mathbf{u}_m, \qquad
    \mathbf{J} = q(\rho_p \mathbf{u}_p - \rho_m \mathbf{u}_m).
\end{equation}

The perturbation amplitude is taken to be small ($A \ll 1$), and is set to $A = 10^{-3}$ in the present simulations to ensure a clear separation between the perturbation and the background flow. In particular, this guarantees that $u_x = U_0 + \mathcal{O}(A) \approx U_0$ at leading order, allowing the magnetic coupling to be treated consistently within the linear regime. This choice is smaller than that used in the quasi-electric case to ensure that the perturbation remains subdominant relative to the imposed background velocity.

Under this ordering,
\begin{equation}
    \rho_q \sim \mathcal{O}(A), \qquad \mathbf{u}_{\mathrm{rel}} \sim \mathcal{O}(A),
\end{equation}
while the background velocity $U_0$ remains finite in lattice units (e.g.\ $U_0 = 0.06$). The current density then scales as
\begin{equation}
    J_x \sim q U_0 \rho_q \sim \mathcal{O}(A), \qquad
    J_y \sim q \rho_0 u_{\mathrm{rel},y} \sim \mathcal{O}(A).
\end{equation}

From the magnetic Poisson equation, the resulting field satisfies $B_z \sim \mathcal{O}(A)$, since the source term $(\boldsymbol{\nabla} \times \mathbf{J})_z$ is itself of order $\mathcal{O}(A)$. The magnetic field is sourced by the curl of the current density,
\begin{equation}
    (\boldsymbol{\nabla} \times \mathbf{J})_z = \partial_x J_y - \partial_y J_x.
\end{equation}
Given the chosen initialisation, all fields are assumed to vary only in the $y$-direction, implying $\partial_x(\cdot)=0$. Consequently, the contribution from $J_y$ does not enter the magnetic source term, and the field is determined solely by the spatial variation of $J_x$.

The Lorentz (magnetic) force contribution in the $y$-direction is given by
\begin{equation}
    (F_s^{(M)})_y \sim q_s u_{s,x} B_z \sim q U_0 B_z \sim \mathcal{O}(A),
\end{equation}
indicating that the magnetic force enters at the same order as the pressure gradient term. In the absence of the background velocity ($U_0 = 0$), the Lorentz force would scale as $\mathcal{O}(A^2)$ and would not contribute to the linearised dynamics. The $x$-component scales as $(F_x^{(M)})_s \sim q_s u_{s,y} B_z = \mathcal{O}(A^2)$ and is therefore neglected in the linearised system, whereas the $y$-component contains a leading-order contribution due to the background flow.

\subsection{Governing equations and linearisation}

The difference and continuity equations follow directly from the quasi-static electric formulation (\autoref{eq:charge_continuity}), and the momentum difference equation retains the same structure as in \autoref{eq:momentum_diff_continuity}. The forcing difference now consists of the unchanged interspecies drag contribution together with a magnetic forcing term arising from the Lorentz interaction, denoted by $(\mathbf{F}_p^{(M)} - \mathbf{F}_m^{(M)})$.

The drag contribution remains unchanged from \autoref{sec:phi_LB_derivation}, and under the linearisation $\rho_p = \rho_m = \rho_0$ gives
\begin{equation}
    \mathbf{F}_p^{(D)} - \mathbf{F}_m^{(D)} = -2\rho_0 \nu_{pm} \mathbf{u}_{\mathrm{rel}}.
\end{equation}

The magnetic contribution differs fundamentally from the electrostatic forcing structure. For each species,
\begin{equation}
    \mathbf{F}_s^{(M)} = q_s \mathbf{u}_s \times \mathbf{B},
\end{equation}
so that the magnetic part of the force difference is
\begin{equation}
    \mathbf{F}_p^{(M)} - \mathbf{F}_m^{(M)} = q (\mathbf{u}_p + \mathbf{u}_m) \times \mathbf{B}.
\end{equation}
Here the sum arises directly from the opposite charge signs ($q_p = +q$, $q_m = -q$).

As only the background flow contributes at leading order, the forcing reduces directly to its transverse component. The $x$-component is $\mathcal{O}(A^2)$ and is neglected. We therefore obtain
\begin{equation}
    (F_p^{(M)} - F_m^{(M)})_y = -2 q U_0 B_z.
\end{equation}

Substituting into the momentum difference equation of \autoref{eq:momentum_diff_continuity}, and retaining only $\mathcal{O}(A)$ contributions, yields a single active forcing channel in the $y$-direction. The $x$-component is $\mathcal{O}(A^2)$ and is therefore not retained in the linearised system.

\subsection{Fourier reduction}

We consider a single-mode perturbation in the $y$-direction and introduce the Fourier representations
\begin{equation}
    \rho_q(y,t) = \hat{\rho}_q(t)\, e^{i k y}, \qquad
    u_{\mathrm{rel}}(y,t) = \hat{u}_{\mathrm{rel}}(t)\, e^{i k y},
\end{equation}
with $k \equiv k_y$.

Substituting into the governing equations yields the same spectral structure as in the electric case (see \autoref{eq:fourier_charge_continuity} and \autoref{eq:fourier_momentum}), with the only modification arising from the magnetic forcing term.

The magnetic field is obtained from the Poisson equation
\begin{equation}
    \nabla^2 B_z = -(\boldsymbol{\nabla} \times \mathbf{J})_z.
\end{equation}

Using the one-dimensional structure ($\partial_x = 0$) and the leading-order current $J_x \approx q U_0 \rho_q$, this reduces to
\begin{equation}
    \partial_y^2 B_z = \partial_y J_x.
\end{equation}

In Fourier space this becomes
\begin{equation}
    -k^2 \hat{B}_z = ik\, \hat{J}_x,
\end{equation}
so that
\begin{equation}
    \hat{B}_z = -\frac{ik}{k^2} \hat{J}_x.
\end{equation}

Substituting $\hat{J}_x = q U_0 \hat{\rho}_q$ gives the closure relation
\begin{equation}
    \hat{B}_z = -\frac{ik}{k^2}\, q U_0 \hat{\rho}_q.
\end{equation}

Following the same reduction as in the quasi-electric case (see \autoref{eq:fourier_oscillator_charge_equation}), and substituting the magnetic forcing contribution, the governing equation for $\hat{\rho}_q$ becomes
\begin{equation}
    \partial_t^2 \hat{\rho}_q + \left(2\nu_{pm} + \nu k^2\right)\partial_t \hat{\rho}_q + \left(k^2 c_s^2 - 2q^2 U_0^2\right)\hat{\rho}_q = 0.
\end{equation}

In the magnetic case, the same reduction applies, with the only modification arising in the effective restoring term. The corresponding equation takes the form
\begin{equation}
    \partial_t^2 \hat{\rho}_q + \gamma\,\partial_t \hat{\rho}_q + \omega_0^2\,\hat{\rho}_q = 0,
\end{equation}
with the same damping coefficient
\begin{equation}
    \gamma = 2\nu_{pm} + \nu k^2,
\end{equation}
but a modified natural frequency
\begin{equation}
    \omega_0^2 = k^2 c_s^2 - 2q^2 U_0^2.
\end{equation}

The magnetic contribution therefore enters with the opposite sign to the quasi-electric case, modifying the effective restoring term in the oscillator equation. Consequently, the oscillation frequency becomes dependent on the background velocity $U_0$, reflecting the coupling between the imposed flow and the magnetic field generation mechanism.

The resulting system retains the same damped harmonic oscillator structure as in the electric case, with the modified coefficient determining the oscillation dynamics.

\bibliographystyle{elsarticle-num}

\bibliography{references}

\end{document}